# Correlation of Electron-phonon Coupling Strength with Interstitial Anionic Electrons in Li-S Superconducting Electrides under Pressure

Qiuzaicheng Tian,[1] Wei Nong,[1,*] Kostya S. Novoselov[2] and Kedar Hippalgaonkar[1,2†]

[1] School of Materials Science and Engineering, Nanyang Technological University, 50 Nanyang Avenue, Singapore 639798, Singapore
[2] Institute for Functional Intelligent Materials, National University of Singapore, Singapore, Singapore
*Contact author: wei.nong@ntu.edu.sg
†Contact author: kedar@ntu.edu.sg

**ABSTRACT**. The association between the spatial topology of the charge distribution of interstitial anionic electrons (IAEs) in electride superconductors and electron-phonon coupling (EPC) strength remains poorly understood. Here, we investigate this relationship in lithium-rich sulfides identified through particle swarm optimization combined with first-principles calculations at pressure up to 100 GPa. Several previously unreported metallic phases were uncovered ranging from $Li_3S$ to $Li_7S$ with IAEs found in all phases. Interestingly, C2/m $Li_6S$ exhibits a connected IAE geometry and a predicted critical temperature ($T_C$) of 10.6 K at 50 GPa. Its $T_C$ further increases to 24.6 K at 90 GPa, which is one of the highest $T_C$ values among electride superconductors at this pressure. Our analyses indicate that in C2/m $Li_6S$ at 50 GPa, strong-EPC phonon modes preferentially involve Li vibrations near connected interstitial regions (IAE3) over those near localized cages (IAE1), demonstrating spatial selectivity among distinct IAE environments. Such spatial selectivity is enhanced following by elevated $T_C$ with increasing pressure. More importantly, the state-resolved EPC strength is positively correlated with the $k$-resolved local density of states integrated over the real-space basins of IAE3, but negatively correlated with that integrated over the localized IAE1 basin. Together, these observations highlight the unequal participation of interstitial electrons in superconductivity depending on their spatial topology. Our work provides insights into Li-S electride superconductors below megabar pressures and establishes a quantitative framework to examine the influence of IAE spatial topology on superconductivity in electrides.

## I. INTRODUCTION

Electrides are a type of materials in which valence electrons occupy interstitial regions of a crystal lattice rather than being localized around a nucleus (host atom), and thereby acting as anions [1,2]. These electrons are commonly referred to as interstitial anionic electrons (IAEs). The lattice voids confined by surrounding atoms contain quantized orbitals, which allow electrons to form and occupy such specific quantum states [3]. Depending on the geometric arrangements and connection (topology) of charge distribution of IAEs, electrides can be classified into zero-dimensional (0D) [4,5], one-dimensional (1D) [6,7], two-dimensional (2D) [8–11], and three-dimensional (3D) electrides [12–14], corresponding to localized cages, channels, planes, or more extended networks respectively. Beyond the topological classification, more recent work have emphasized that IAEs are in a near-free-electron states where electron energy exceeds the potential barrier maximum, making electrides attractive candidates for investigation of quantum electronic transport [15]. Notably, several electrides have been experimentally shown to superconduct, for example, the first superconducting inorganic 0D electride $[Ca_{24}Al_{28}O_{64}]^{4+}(4e^-)$ was synthesized at the ambient pressure and exhibits a temperature ($T_C$) of 0.4 K [5,16], and 1D electride $Nb_5Ir_3$ was experimentally demonstrated to have $T_C$ of 9.4 K [17].

While both interstitial and atomic orbital energy increase with pressure, the change of atomic orbital energy is often larger than the interstitial orbital energy, therefore, electride formation is more thermodynamically favorable under high pressure [18]. This leads to the exploration of novel high pressure electrides that are otherwise unstable at ambient conditions [19–21]. Several pressure-stabilized superconducting electrides have been predicted, in particular of lithium-rich compounds [22–29]. Elemental lithium is highly electropositive, and under high pressure, the electron of s orbital can easily detach from the nucleus and shift to the interstitial region, effectively forming IAEs [30,31]. In compounds with non-metallic electronegative elements, excess lithium can donate charges beyond what are required to form a conventional ionic bonding, creating conditions favorable for electron cumulation in the lattice voids. Electrides containing lithium and non-metallic element include C2/c $Li_6P$ with connected dumbbell-shaped IAEs and $T_C$ = 39 K at 270 GPa [32], R-3m $Li_6C$ with 0D cage-like IAEs and $T_C$ = 10 K at 80 GPa [33], P6/mmm $Li_5C$ with 2D IAEs and $T_C$ = 48.3 K at 210 GPa [34], P6/mmm $Li_7As$ with 0D IAEs and $T_C$ = 38.4 K at 150 GPa [6]. Binary electrides with lithium and metal exhibit superionic states and superconductivity, for instance, C2/m $Li_6Al$ with 0D IAEs and $T_C$ = 29 K at 150 GPa [35], Fm-3m $Li_8Au$ with 0D IAEs and $T_C$ = 73.1 K at 250 GPa [36], R-3m $Li_6Ga$ with 1D IAEs and $T_C$ = 15.2 K at 240 GPa [37]. The record-breaking I4/mmm $Li_4Rh$ was reported to have a $T_C$ = 108.2 K at 300 GPa [38], and the same structural prototype I4/mmm $Li_4Co$ reaching 123.5K at 413 GPa [39]. These emphasize that high pressure is often needed to achieve a significant $T_C$ within superconducting electrides.

Sulfur exists as a molecular crystal of $S_8$ at the ambient pressure and experiences a metallic phase transformation around 90 GPa, and exhibits a $T_C$ of 10.1 K at approximately 93 GPa [40–43]. Sulfur compounds are most known by extraordinary superconducting hydrides, $H_3S$ (203 K at 155 GPa), which was realized experimentally [44,45]. Regarding the Li-S system, to the best of our knowledge, prior work mainly focused on ultrahigh pressures [46–48]. The earliest work by Kokail et al. predicted a series of phases up to 700 GPa (Pm-3m $Li_3S$ at 20 GPa, I4/mmm $Li_3S$ at 220 GPa, Fm-3m $Li_3S$ at 640 GPa, R3m $Li_4S$ at 290 GPa, Cmmm $Li_5S$ at 15 GPa, Immm $Li_5S$ at 130 GPa) with IAEs present in Pm-3m $Li_3S$, I4/mmm $Li_3S$ and Immm $Li_5S$ [46]. Within investigated electrides, only Immm $Li_5S$ shows a $T_C$ of 8.6 K at 500 GPa, on the other hand, $Li_3S$ without IAEs excels with a $T_C$ of 50.1 K at 640 GPa. Hence, it emphasizes the inherent weak coupling of localized IAEs to lattice vibration which leads to weak superconductivity. More recent work expanded the composition to $Li_{12}S$ also focusing on ultrahigh pressure. Noticeably, C2/c $Li_9S$ exhibits connected IAEs enclosed in Li polyhedral cavities, which are shown to have strong coupling with host atoms, and predicted to have a $T_C$ of 53.3 K at 600 GPa [47].

The Li-rich S compounds at moderate and low pressure remain systematically underexplored, and the associated electronic behavior and superconductivity are unknown. The established stable phases of Li-rich S composition up to 100 GPa are Pm-3m $Li_3S$, Cmmm $Li_5S$, Cm $Li_7S$, R3 $Li_9S$ and Cmcm $Li_{12}S$. Kokail et al. employed a large pressure interval during screening, which potentially limited the identification of phases that are only stable over a narrow pressure range. To date, the low- and moderate-pressure phase diagram of lithium-sulfur system is still not well established. The similar electride and superconductivity behavior at ultrahigh pressure in Li-rich S compounds are also likely to occur at lower pressure, hence we are intrigued to explore other captivating Li-rich S phases under moderate pressure.

In addition, the effect of IAEs on the underlying superconductivity mechanism remains strongly composition- and structure-dependent. In systems such as $Li_6P$ [32], $Li_8Au$ [36], $Li_9S$ [47], IAEs contribute significantly to superconductivity through enhanced electron-phonon coupling (EPC). In contrast, the superconductivity in $Li_6C$ [33], $Li_6Pd$ [49] and $Li_5Si$ [50] is primarily attributed to host electrons rather than IAEs. Experimentally, the IAEs in $La_3In$ has been shown to participate actively in EPC [15]. Although superconductivity has been reported for all IAE’s dimensionalities, no simple relation between spatial connectivity of IAEs and coupling strength has been established. For instance, connected 2D electride states have been associated with strong EPC in $Li_6P$ [32], whereas more localized 0D IAEs in $Li_8Au$ have also been shown to promote a high $T_C$ [36]. A previous study comparing IAE connectivity across isostructural $Li_{10}X$ electrides (X = As, Sb and Te) suggested that enhanced IAE connectivity may favor stronger EPC [6]. The more recent work on $Li_6Mg_2P$ further demonstrates that inequivalent IAEs within the same structure can contribute differently to states near Fermi level and to electron-phonon interactions, with the more delocalized IAE playing the dominant role [51]. However, the evidence remains largely qualitative. Changes in IAE topology are generally accompanied by variations in structure, composition, and pressure, making it challenging to isolate the effect of spatial topology on EPC strength. Moreover, the topology obtained from electron localization function (ELF) characterizes the geometry and connectivity of interstitial electron distribution, yet it does not reveal whether the electronic states contributing to superconductivity occupy these regions in real space. Consequently, the relationship between IAE topology and EPC remains elusive, and it is unclear whether strong-EPC Fermi surface states preferentially occupy particular interstitial regions.

In this work, we revisited the Li-S phase diagram with Li-rich S compositions over selected pressures of ambient pressure, 20, 50 and 100 GPa through first-principles based crystal structural prediction. Several unreported metallic Li-rich S phases were unrevealed, with high pressure phase thermodynamically stable or near-stable. Remarkably, representative phases show superconductivity at pressure far below prior Li-S electrides. $Pmn2_1$ $Li_5S$ was predicted to have a $T_C$ of 1.2 K at ambient pressure while a $T_C$ of 10.6 K was found for C2/m $Li_6S$ at 50 GPa, and further increases to 24.6 K at 90 GPa. Such enhancement with pressure is associated with softening of transverse acoustic modes of Li atoms coordinating connected IAEs. We combined the state-resolved EPC parameter $\lambda_{nk}$ with an integrated local density of states over real space volumetric basins of Li, S and IAEs, allowing a quantitative comparison of $\lambda_{nk}$ between states with various LDOS. In C2/m $Li_6S$ at 50 GPa, the strong-EPC electronic states tend to occupy more connected IAE regions while states with low coupling preferably localize around more isolated, cage-like interstitial sites. These results suggest that interstitial electrons are not equally active in superconductivity, and their relevance may depend on spatial topology. This work provides a quantitative framework for examining the influence of spatial connectivity of IAE basins on state-resolved EPC strength.

## II. COMPUTATIONAL METHODS

We conducted crystal structure prediction using particle swarm optimization based CALYPSO software to seek thermodynamically stable phases in Li-S system [52,53]. Local structural relaxation and electronic property were calculated within the density functional theory (DFT) framework implemented by Vienna *ab initio* simulation package code [54–58]. The electron-ion interaction is described by the projector augmented-wave pseudopotential with valence electron configuration of $2s^1$ for lithium and $3s^2 3p^4$ for sulfur atoms [59,60]. Perdew-Burke-Ernzerhof functional within the generalized gradient approximation was used for exchange-correlation functional [61]. The Monkhorst-Pack *k*-mesh [62] with a spacing of 0.15 $\text{Å}^{-1}$ in reciprocal space and a kinetic energy cutoff of 520 eV were adopted. To validate the lattice dynamic stability, phonon dispersion curves, participation ratio and phonon density of states were computed using supercell finite displacement method implemented within auto-kappa code [63]. Seek-path tool was utilized to generate high-symmetry path [64,65]. The interstitial electron site candidates are positioned based on high ELF region [66], and then confirmed by the non-nuclear attractors (NNA) coordinates and the associated negative Laplacians through Quantum Theory of Atoms in Molecules (QTAIM) analysis using Critic2 code [67]. The NNA sites are defined by a (3, −3)-type critical point in QTAIM analysis, which indicates that all curvatures in the 3D space are negative, leading to a local maximum of charge density.

Electron-phonon coupling is computed within the density functional perturbation theory implemented in the QUANTUM ESPRESSO package [68,69], using norm-conserving pseudopotential for Li and S [70]. Convergence tests for both kinetic energy cutoff and *k*-point density were employed for each phase. The superconducting transition temperature was predicted based on Allen-Dynes modified McMillan equation [71,72] through EPW module [73–75] within QUANTUM ESPRESSO, in which the state(*k*)-resolved EPC strength for electronic states near the Fermi level were also calculated. The real-space basins ($\Omega$) of atom and IAEs are assigned based on zero flux charge density gradient following Bader charge partition scheme [76,77]. The basin-integrated band- and *k*-resolved local density of states (B-iLDOS, or $\Delta_{nk}$) with energy $\epsilon$ is defined as

$$\Delta_{nk}(\Omega_{\text{A}}, \epsilon) = \sum_{\mathbf{r} \in \Omega_{\text{A}}} \left| \psi_{nk}(\mathbf{r}) \right|^2 \delta(\epsilon - \epsilon_{nk}) \tag{1}$$

where $\Omega_{\text{A}}$ is the volumetric basin assigned to region A (Li, S or IAE); $\psi_{n\boldsymbol{k}}(\mathbf{r})$ and $\epsilon_{nk}$ are the Bloch eigenstate and eigen energy of the system calculated from ground-state DFT calculations; $\delta(\epsilon - \epsilon_{nk})$ is the Dirac delta function; $n$ denote the electronic band index, and $\mathbf{r}$ is the real space coordinate. Here, the electronic states at the Fermi level are of interest, so $\epsilon = E_{\text{F}}$ is set. A Heaviside step function, $H(\sigma - |E_{\text{F}} - \epsilon_{nk}|)$ with $\sigma$ = 0.1 eV is employed to approximate the Dirac delta function such that the states near Fermi level (within ±0.1 eV) were selected. For each Bloch eigenstate, the wavefunction normalization over the real space guarantees that

$$\sum_{\text{A}} \Delta_{nk}(\Omega_{\text{A}}, E_{\text{F}}) = 1 \tag{2}$$

More computational details can be found in Supplement Material including the relationship of B-iLDOS with the local density of states (LDOS), and DOS.

## III. RESULTS AND DISCUSSIONS

### A. Phase Stability

To evaluate the thermodynamic stability of predicted Li-S phases, the formation enthalpy ($\Delta H_{\text{f}}$, **Eq. S1**) was calculated using the reported elemental stable phases of Li [78,79] and S [41] at corresponding pressures. The calculated results are shown in **FIG. 1**(a). The structure transitions under pressure are given by the composition-pressure phase diagram [**FIG. 1**(b)]. The $Li_2S$ phases at ambient and elevated pressure that have been confirmed experimentally were reproduced, namely Fm-3m, Pnma, $P6_3/mmc$ at the ambient pressure, 20 GPa and 50 GPa respectively. The transition from Fm-3m to Pnma occurs at approximately 10 GPa, followed by transformation to $P6_3/mmc$ around 35 GPa, which matches with the experimental reports [80,81]. This validates the applicability of the DFT approximation used and the particle swarm optimization. The convex hull at each pressure is constructed from the formation enthalpy of all investigated compositions and predicted phases. Notably, several novel phases with compositions of $Li_3S$, $Li_4S$, and $Li_7S$ located on the convex hull, referred to as stable hereafter, are uncovered under various pressures. Additionally, some phases with the energy above the hull ($E_{\text{hull}}$) < 10 meV/atom were predicted and classified as near hull, represented by $Li_5S$ and $Li_6S$. The phases with $E_{\text{hull}}$ > 10 meV/atom are typically those at ambient pressure. Nevertheless, the dynamic stability for all predicted phases in **FIG. 1**(b) was validated through phonon dispersions from lattice dynamics as implemented in auto-kappa code [63], which do not show any imaginary phonon modes (**FIG. S1**).

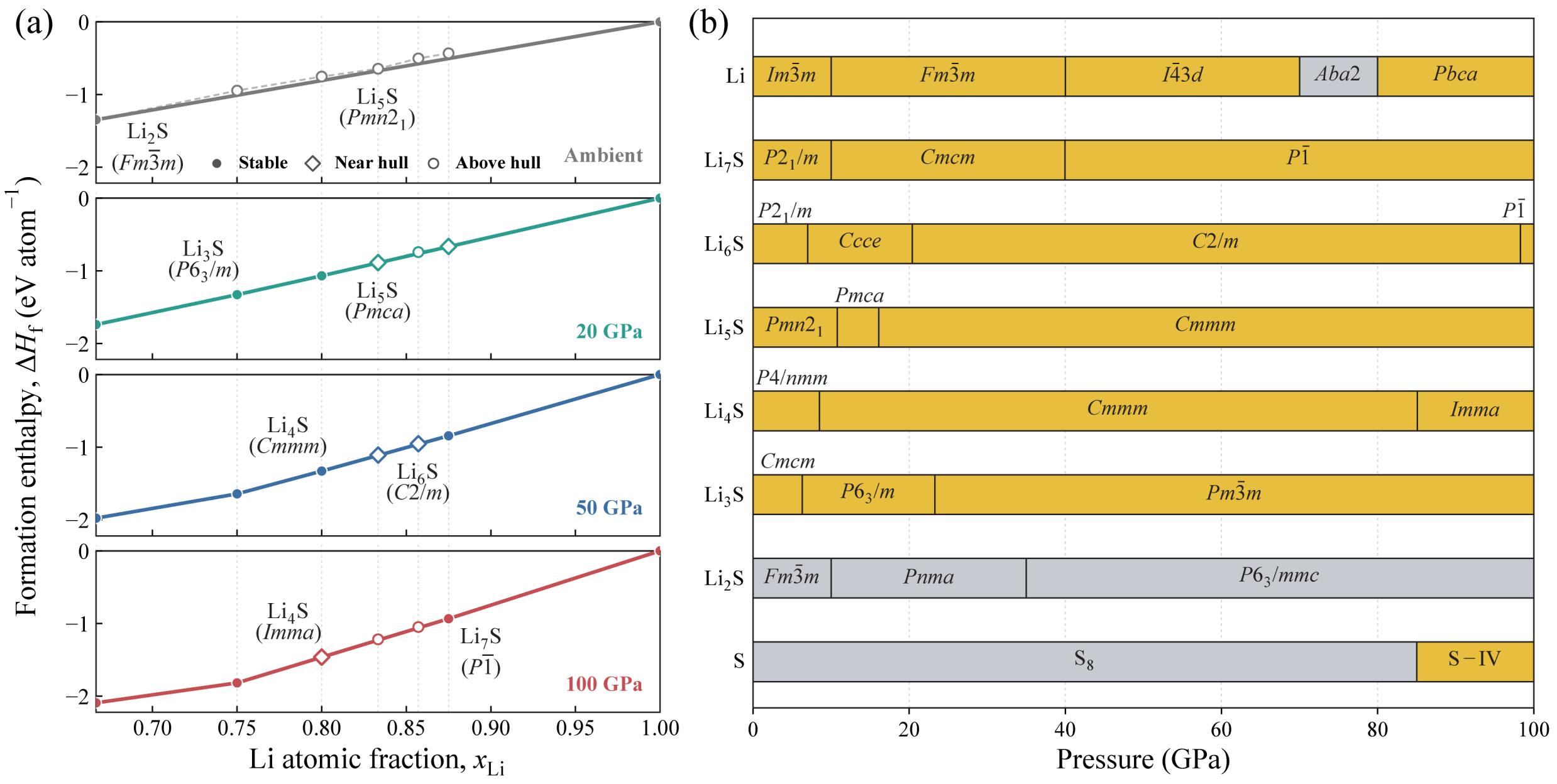

**FIG. 1**. (a) Convex hull of Li-rich compositions at ambient pressure, 20 GPa, 50 GPa and 100 GPa. The closed circle, diamond and open circle represent on-the-hull, near-hull and above-hull respectively. (b) Pressure-composition phase diagram of all predicted phases with lattice stability up to 100 GPa. Yellow and grey region represent conductive and insulating phases respectively. Detailed formation enthalpy and $E_{hull}$ are included in **Table S1** in Supplementary Material.

The novel $P6_3/m$ $Li_3S$ phase on the convex hull is stabilized from ~6 GPa, which has a lower formation enthalpy compared with the Pm-3m phase predicted in earlier study [46]. A transition of $P6_3/m$ $Li_3S$ to the known Pm-3m phase at 23 GPa is observed, which remains on the convex hull up to the investigated pressure. An unreported, stable Cmmm $Li_4S$ phase is initially identified at 20 GPa with predicted stability extending up to 85 GPa. This stable phase occurs at a pressure much lower than previously thought for $Li_4S$, which was R3m symmetry at 290 GPa [46]. Ambient pressure phases exhibit a positive $E_{hull}$ across all Li-rich compositions, with $Pmn2_1$ $Li_5S$ having the lowest $E_{hull}$ of 28 meV/atom. $Li_5S$ stabilizes as Pmca phase with $E_{hull}$ of 4 meV/atom at 20 GPa, which is a novel metastable phase at a pressure just below the reported Cmmm phase in a previous study [46]. Regarding $Li_6S$, the most stable phase occurs at 50 GPa as C2/m, located just 6 meV/atom above the convex hull. It is predicted to have a wide stability pressure range from approximately 20 GPa to 100 GPa. For the Li-richest phases, i.e., $Li_7S$, P-1 is found to be stable at both 50 and 100 GPa while lower pressure phases are metastable. Comparing with the previously found Cm $Li_7S$ at 100 GPa [47], the newly identified P-1 phase is only 6 meV per atom higher in formation enthalpy, suggesting a complex potential energy surface.

## B. Crystal Structures and Interstitial Electrons

Given the substantial electronegativity difference between lithium and sulfur elements, the Li atom tends to donate one electron while S atom can accept up to only two electrons. This leads to excess electrons in Li-rich compositions, which potentially accumulate in the interstitial regions. The predicted Li-rich sulfides are expected to exhibit electride character. Their ELFs reveal pronounced electron localization in interstitial regions and further supported by the identification of non-nuclear attractors (NNA) and negative Laplacians of the electron density (**FIG. S2**). The IAE positions defined by high ELF regions overlap strongly with NNA sites, with the median distance of only 0.07 Å between the ELF and QTAIM defined positions, providing topological evidence for localized interstitial electrons.

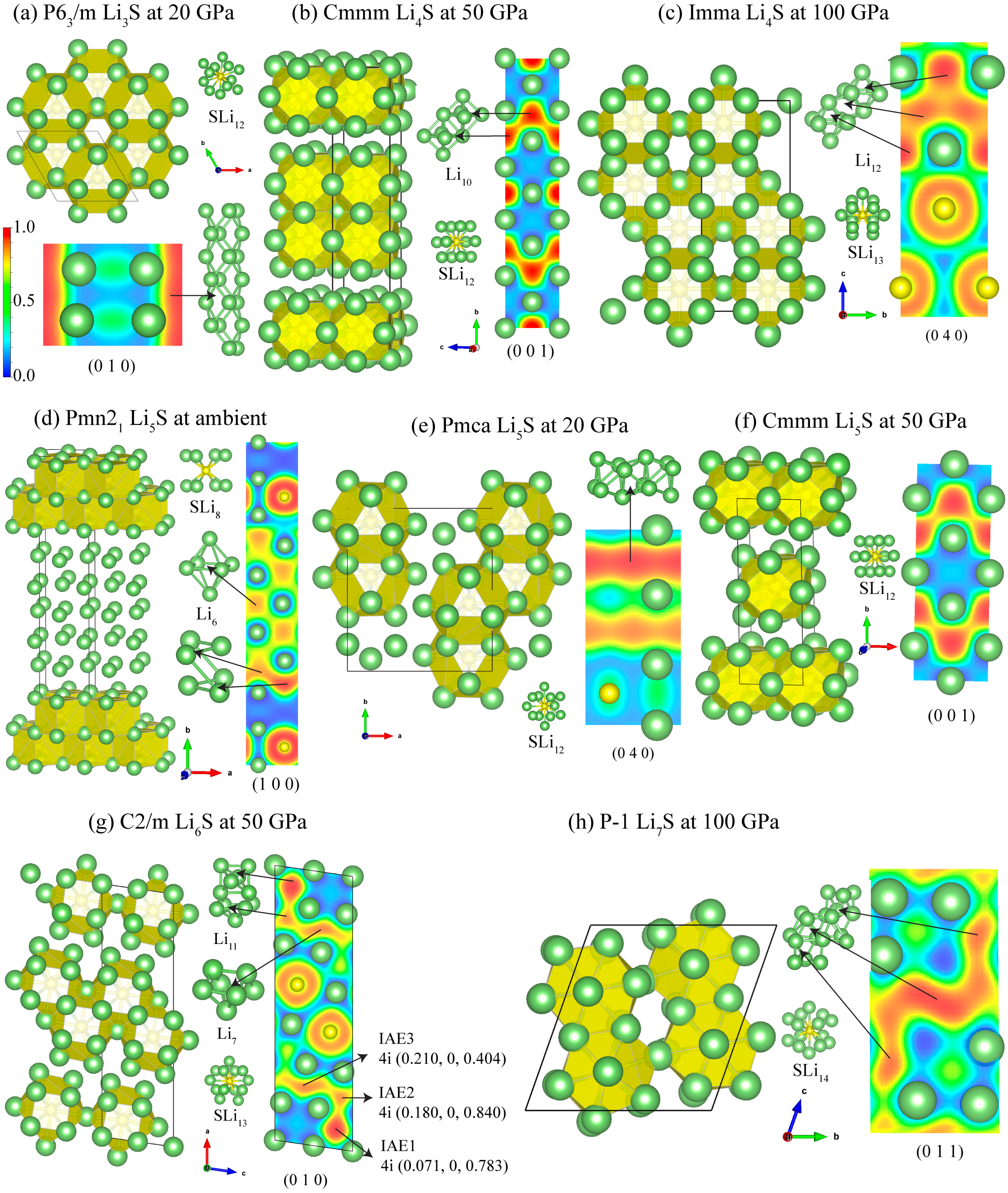

**FIG. 2**. Crystal structure and electron localization function (ELF) of representative phases. (a) $P6_3/m$ $Li_3S$ at 20 GPa, (b) Cmmm $Li_4S$ at 50 GPa, (c) Imma $Li_4S$ at 100 GPa, (d) $Pmn2_1$ $Li_5S$ at ambient pressure, (e) Pmca $Li_5S$ at 20 GPa, (f) Cmmm $Li_5S$ at 50 GPa, (g) C2/m $Li_6S$ at 50 GPa, and (h) P-1 $Li_7S$ at 100 GPa. Arrows in high ELF regions denote interstitial anionic electrons with the Li confinement environment shown. Green and yellow sphere represent lithium and sulfur atoms respectively. All atoms in the ELF maps are located directly on the plane except for (a) and (e) where atoms are located above the plane.

Considering common structural motif and phase novelty, only several representative phases are chosen to illustrate the atomic geometry and ELF map [**FIG. 2**] while the others are given in Supplemental Material. For $Li_3S$, $P6_3/m$ phase is composed of $SLi_{12}$ polyhedral units interconnected through face-sharing [**FIG. 2**(a)]. The ELF map for $P6_3/m$ shows significant electron localization in the 1D channel along c axis, which is bounded by surrounding Li atoms in tube-like arrangements, implying the electride nature. The Cmmm $Li_4S$ structure consists of S-centered $SLi_{12}$ cuboctahedra with distorted pairs sharing a face along the b axis to form distinct structural blocks [**FIG. 2**(b)]. Between adjacent blocks, IAEs localize at the center of $Li_6$ octahedral cages extending parallel to the a-c plane, forming a relatively isolated topology. $Li_5S$ of the same Cmmm phase retains same structural motif as $Li_4S$, but its stacking sequence alternates between single and paired cuboctahedra [**FIG. 2**(f)]. Correspondingly, Cmmm $Li_5S$ has an interstitial electron topology closely resembling that of Cmmm $Li_4S$. $Pmn2_1$ $Li_5S$ crystal structure consists of S-centered cubic polyhedra and an array of Li atoms outside these coordination units [**FIG. 2**(d)]. The latter are separated by approximately 3 Å, and form various edge-sharing octahedral cages accommodating interstitial electrons.

In $Li_6S$ and $Li_7S$, the IAE topologies become more complex owing to larger unit cells and lower symmetries. C2/m $Li_6S$ can be viewed as a series of irregular $SLi_{13}$ polyhedron staggered through face-sharing, leading to anisotropic cavities between polyhedral [**FIG. 2**(g)]. Interestingly, IAEs are mainly localized in interstitial regions confined by $Li_{11}$ and $Li_7$ units with the ELF maps showing a weakly connected topology. For further discussions, the localized electrons within octahedron of $Li_{11}$ sublattice is labelled as IAE1 and the adjacent lobe-like feature IAE2, and more elongated electron distribution in $Li_7$ cavity IAE3. Their symmetry-inequivalent center position is given by the Wyckoff coordinates. P−1 $Li_7S$ is comprised of S-centered polyhedra with a coordination number of 14, one of the highest among all predicted phases [**FIG. 2**(h)]. Neighboring polyhedra share faces and further joined through common vertices, forming a globally continuous interstitial network occupied by IAEs.

## C. Electronic Properties

All predicted Li-rich phases are metallic, as evidenced by their bands crossing the Fermi level (**FIG. S3**). To trace the origin of metallicity and clarify the contribution of IAEs to the electronic states at Fermi level, the electronic density of states projected onto atomic orbitals and IAEs (pDOS) were computed as seen in **FIG. 3**(a-g). Remarkably, across investigated compositions and pressures, IAEs contribute substantially to DOS across a wide energy range of valence bands (−3 to 0 eV), especially at Fermi level, or DOS($E_F$). The large contribution by IAEs extends to approximately −3 eV, below which the electronic states are predominantly derived from S 3p orbital with little hybridization with IAEs and Li atoms. The normalized number of electronic states of the three projectors, i.e., Li, IAE and S, at DOS($E_F$) were given in **FIG. 3**(h). Noticeably, the IAEs in $Pmn2_1$ $Li_5S$ phase at ambient pressure gives the strongest contribution to the DOS($E_F$) with a ratio of 72%, while weaker contribution from Li and S, which is consistent with the observations from **FIG. 3**(d). For Pmca $Li_5S$ at 20 GPa, the IAE projection also indicates a considerable contribution to DOS($E_F$) [**FIG. 3**(e)]. The contributions from three projectors while become comparable, especially in Imma $Li_4S$ at 100 GPa [**FIG. 3**(c)].

Across these phases, the Li 2p contribution is found to be more pronounced than Li 2s, consistent with the structurally induced hybridization widely reported in many other Li-rich electride including $Li_{10}Ge$ [27], $Li_8Au$ [36], $Li_6Ga$ [36,37]. At lower pressure, the occupied valence states are dominated by S 3p character, while at high pressure, S 3d character becomes increasingly prevalent, consistent with previous high pressure studies of S compounds [46,82–84]. At a fixed pressure, the normalized number of electronic states around $E_F$ from IAEs increases with increasing Li content, while that from S reduces accordingly [**FIG. 3**(g)]. In addition to the compositional trend, Bader analysis reveals that charge associated with IAEs reduces with pressure (**FIG. S4**), likely due to smaller interatomic distance and enhanced orbital overlap. Together, these trends correspond to a greater interstitial charge accumulation in more Li-rich phases but reduced at higher pressure. Nevertheless, the persistent IAEs contribution to DOS($E_F$) in predicted phases indicates that these IAEs are generally active near $E_f$ and could participate directly in the electronic state coupled to lattice vibrations.

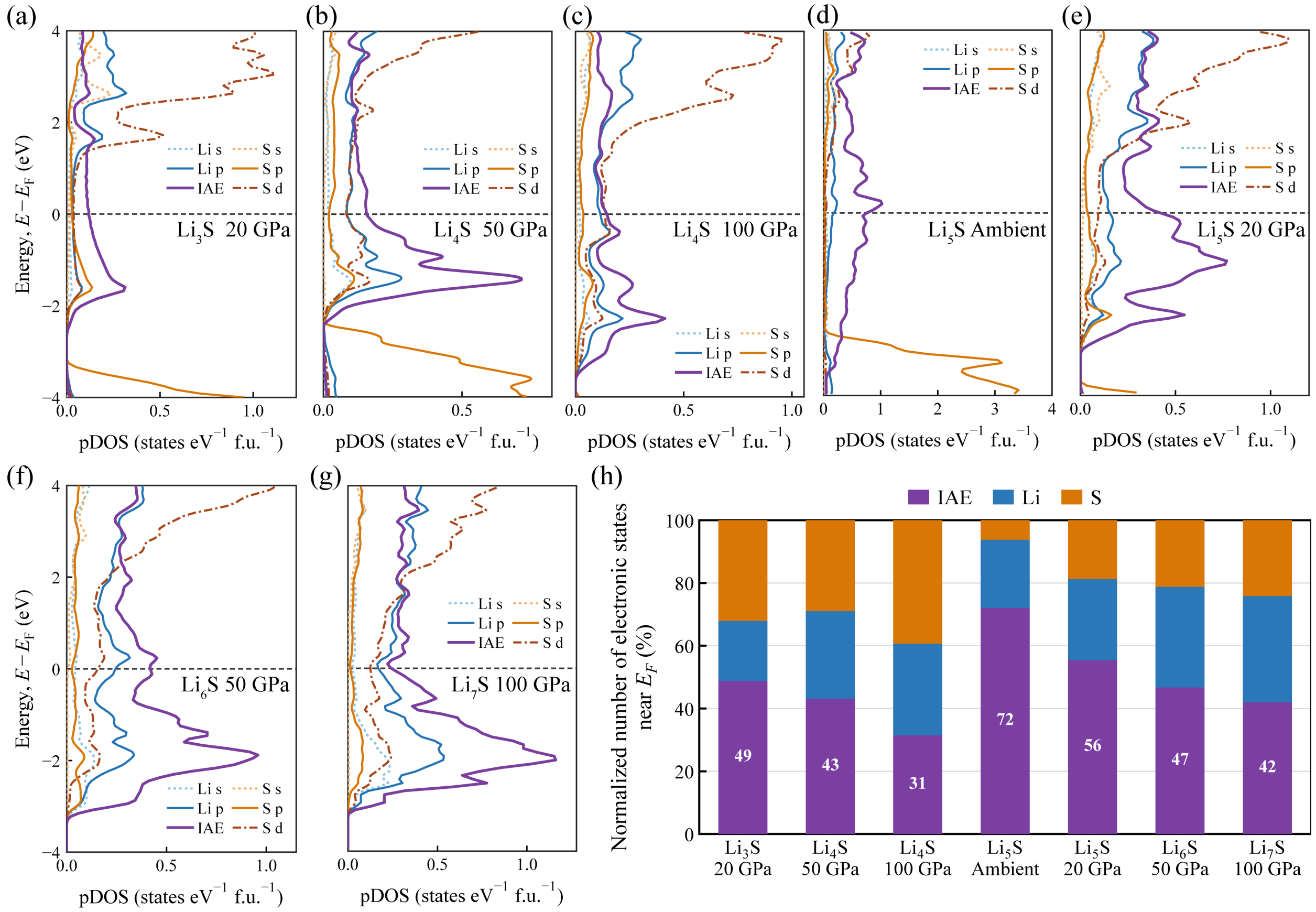

**FIG. 3**. Electronic properties of interstitial anionic electrons. The pDOS per f.u. for (a) $P6_3/m$ $Li_3S$ at 20 GPa, (b) Cmmm $Li_4S$ at 50 GPa, (c) Imma $Li_4S$ at 100 GPa, (d) $Pmn2_1$ $Li_5S$ at ambient pressure, (e) Pmca $Li_5S$ at 20 GPa, (f) C2/m $Li_6S$ at 50 GPa, and (g) P-1 $Li_7S$ at 100 GPa. (h) Normalized number of electronic states partitioned by Li, S and IAEs within 0.1 eV of Ef of representative phases. The pDOS for other predicted phases are included in **FIG. S5**.

## D. Superconductivity

Inspired by the family of Li-rich electrides, we investigated the superconductivity of some predicted phases based on Bardeen-Cooper-Schrieffer (BCS) theory. We estimated the superconducting transition temperatures with results summarized in **Table 1**, using a coulomb potential $\mu^*$ of 0.1 in Allen-Dynes modified McMillan expression for $T_C$ estimation (See Eq. S2 in Supplementary Material). At the ambient pressure, the metastable $Pmn2_1$ $Li_5S$ exhibits a weak superconductivity with $T_C$ of 1.2 K, which is larger than that of $[Ca_{24}Al_{28}O_{64}]^{4+}(4e^-)$ (0.4 K at 1 atm) [5], and R-3 $Li_6Ga$ (0.4 K at 1 atom) [37]. Pm-3m $Li_3S$ exhibits weak EPC and no superconductivity, consistent with previous reports [46]. The strongest EPC phase within the investigated pressure and composition range is C2/m $Li_6S$, exhibiting a relatively high $T_C$ of 10.6 K at 50 GPa, which is greater than Immm $Li_5S$ (8.6 K at 500 GPa), and some of reported Li-rich electride superconductors at similar pressure, such as $Li_6C$ (6.2 K at 60 GPa), $Li_9Si$ (2.0 K at 50 GPa), $Li_{10}Bi$ (4.5 K at 50 GPa) [33,85,86]. Other Li-rich phases at high pressure are predicted to have a $T_C$ ranging from 0.9 K to 1.4 K (**Table 1**). The pressures at which these superconductors are predicted are considerably lower than those in prior studies on Li-S system which generally is > 500 GPa. We also report the logarithmic average phonon frequency $\omega_{log}$ and DOS($E_F$) in **Table 1**.

Despite having $E_{hull}$ of 28 meV/atom, the $Pmn2_1$ $Li_5S$ at ambient pressure is predicted to be superconducting with a low $T_C$ = 1.2 K, as a result of small EPC parameter $\lambda = 0.42$ and low $\omega_{log}$ = 4.7 THz. The phonon dispersions, phonon density of states (PHDOS), Eliashberg spectral function and cumulative EPC of this $Li_5S$ phase is shown in **FIG. 4**(a-b). The low-frequency phonons (< 5 THz) accounts for 46.9% of total $\lambda$ [**FIG. 4**(b)] with distinct soft phonon modes at acoustic branches around Y and Γ [**FIG. 4**(a)]. Those low-frequency modes involve vibrations comparably from both Li and S. Meanwhile, the mid-frequency phonon modes between 5 THz and 12 THz that are predominantly associated with Li vibrations contribute to 52.6% of cumulative $\lambda$, leaving high-frequency range (> 12 THz) accounts for only 0.5% of EPC strength. The mode-resolved EPC reveals that the strongest EPC is given by an acoustic mode with frequency of 0.56 THz near $\Gamma$ point, with a $\lambda_{q,1} = 0.42$, however, a linewidth $\gamma_{q,1} = 0.025$ THz.

**Table 1**. Superconducting properties of the Li-S electrides.

| Composition | $p$ [GPa] | $T_C$ [K] | $\lambda$ | $\omega_{log}$ [THz] | DOS($E_F$) [states $eV^{-1}$ $atom^{-1}$] |
| --- | --- | --- | --- | --- | --- |
| Pm-3m $Li_3S$ | 100 | 0 | 0.09 | 15.6 | 0.09 |
| Cmmm $Li_4S$ | 50 | 0 | 0.14 | 11.4 | 0.11 |
| Imma $Li_4S$ | 100 | 1.03 | 0.35 | 12.9 | 0.12 |
| $Pmn2_1$ $Li_5S$ | 0 | 1.22 | 0.42 | 4.7 | 0.41 |
| Cmmm $Li_5S$ | 50 | 1.34 | 0.39 | 7.8 | 0.16 |
| Cmmm $Li_5S$ | 100 | 0.86 | 0.35 | 9.9 | 0.10 |
| C2/m $Li_6S$ | 50 | 10.6 | 0.65 | 7.5 | 0.20 |
| Cmcm $Li_7S$ | 20 | 1.42 | 0.40 | 6.5 | 0.19 |

The eigenvector associated with this mode is dominated by Li motion within the a-c plane [**FIG. 4**(c)]. Moreover, the collective displacements contain both tangential and radial components respective to IAE site, suggesting a shear-like distortion perturbing the Li cages and Li-IAE distance [**FIG. 4**(c)]. As for the electronic properties, the projected electronic band [**FIG. S3**(e)] shows pronounced Li and IAE character near the Fermi level. These results reinforce the presence of coupling between Li vibrations and electronic states from host Li and interstitial electrons.

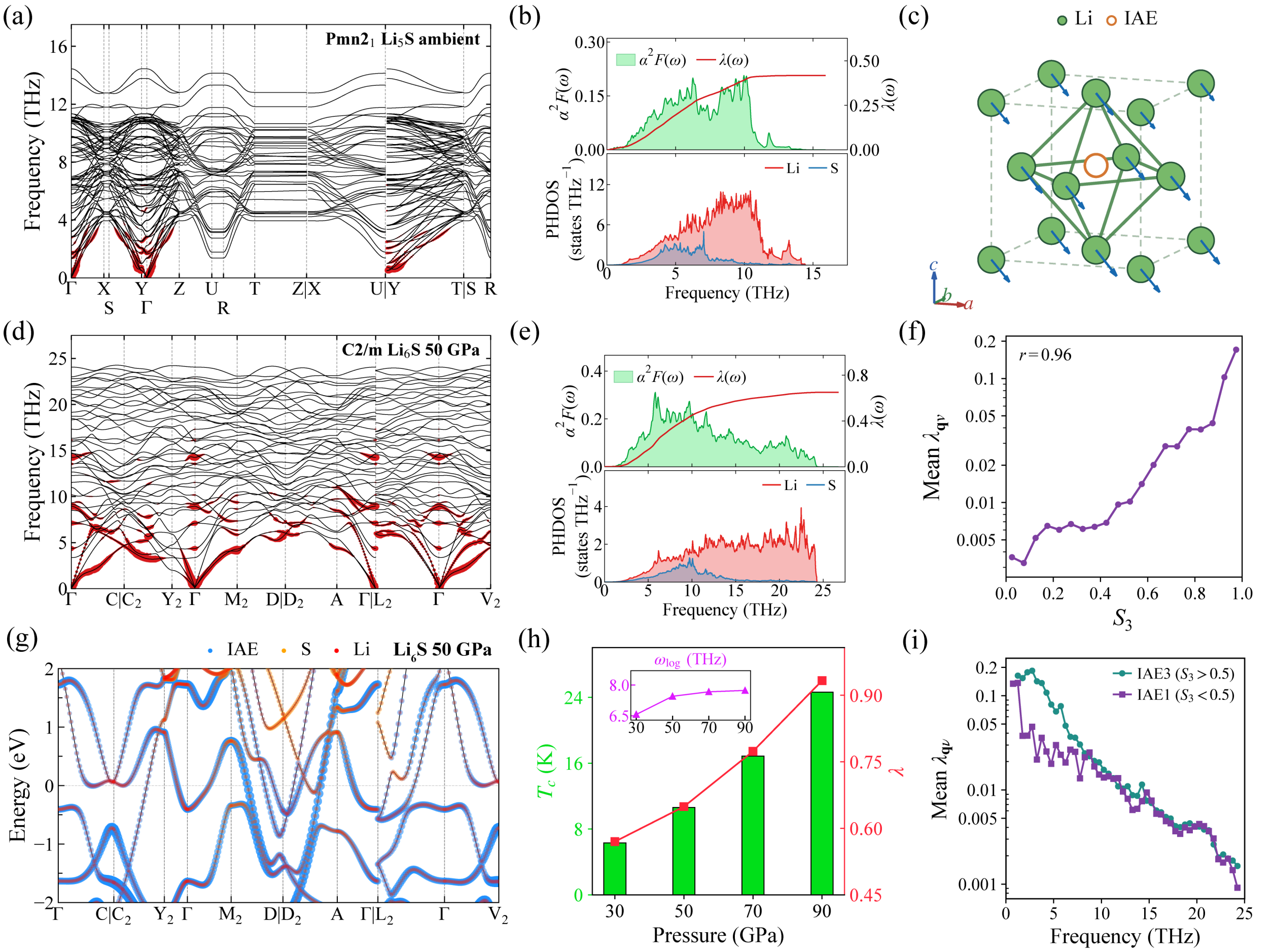

**FIG. 4**. Superconducting properties of representative Li-S electrides. Phonon dispersion curves of (a) $Pmn2_1$ $Li_5S$ at ambient pressure, and (d) C2/m Li6S at 50 GPa. The red highlight is proportional to the mode-resolved EPC parameter $\lambda_{\mathbf{q},\nu}$ at each mode ($\mathbf{q}, \nu$). Frequency-resolved $\alpha^2F(\omega)$, cumulative $\lambda(\omega)$, and PHDOS per primitive unit cell of (b) $Pmn2_1$ $Li_5S$ at ambient pressure, and (e) C2/m $Li_6S$ at 50 GPa. (c) Phonon mode of a strong EPC hot spot in Brillouin zone of $Pmn2_1$ $Li_5S$, only selected atoms are shown. (f) Correlation between mode-resolved EPC $\lambda_{\mathbf{q},\nu}$ and IAE3 phonon participation rate selectivity in C2/m $Li_6S$ at 50 GPa, each point shows the arithmetic mean of $\lambda_{\mathbf{q},\nu}$ within a $S_3$ bin of width 0.05. The Pearson correlation coefficient is calculated between $S_3$ bin centers and the logarithm of the mean electron-phonon coupling strength within the $S_3$ bin. (g) Atomic and IAE projected electronic

band structure along high symmetry path of C2/m $Li_6S$ at 50 GPa with band-resolved Fermi surfaces included in **FIG. S6**. (h) Pressure-dependent $T_C$, EPC parameter $\lambda$ and $\omega_{log}$ of C2/m $Li_6S$ at 30, 50, 70 and 90 GPa. (i) Mean $\lambda_{\mathbf{q},\nu}$ for IAE3-dominant ($S_3 > 0.5$) and IAE1-dominant ($S_3 < 0.5$) mode within a bin width of 0.5 THz. The Fermi surface nesting functions of $Pmn2_1$ $Li_5S$ and C2/m $Li_6S$ are included in **FIG. S7**.

## E. Interstitial Electron-phonon Coupling

In C2/m $Li_6S$, electron-phonon coupling is predominantly associated with Li vibrations. Phonon dispersions along high symmetry path [**FIG. 4**(d)] shows that the strong-EPC phonon modes are mainly those low-frequency acoustic branches near the $\Gamma$ point (along $\Gamma$-C, $\Gamma$-$M_2$ and $\Gamma$-$V_2$ directions). The $\omega_{log}$ of C2/m $Li_6S$ reaches 7.5 THz, with low-, mid-, and high-frequency regions contributing 24%, 55% and 21% of the total $\lambda$ respectively [**FIG. 4**(e)]. The contributions of Li and S atoms in C2/m $Li_6S$ to phonon modes are similar to the case in $Pmn2_1$ $Li_5S$. The Eliashberg spectral function exhibits two peaks at 5.8 and 6.1 THz [**FIG. 4**(e)], arising primarily from Li vibrations with a smaller contribution from S. The projected band structure also reveals strong IAE contributions near $E_F$, establishing the relevance of interstitial electronic states with superconductivity [**FIG. 4**(g)].

To examine Li atom vibration around interstitial regions, phonon eigenvectors and the corresponding mode-resolved EPC were analyzed across the sampled Brillouin zone. The largest mode-resolved EPC parameter, $\lambda_{\mathbf{q},\nu} = 0.53$ occurs at $\mathbf{q} = (0.4, 0.4, 0)$ for the lowest phonon branch ($\nu = 1$) at 3.2 THz. The corresponding eigenvector involves Li displacement mainly tangential to the Li-IAE3 directions in the a-c plane (**FIG. S8**). More generally, we observe that the strong-EPC phonon modes exhibit a site preference associated with the IAE topologies, by quantifying the relative participation of Li atoms surrounding the two types of interstitial regions [**FIG. 4**(f)]. We define the phonon participation ratio of IAE, $PR_X$, as the mean squared displacement of Li atoms within a cutoff distance (2.2 Å) from an IAE center of type X (X = 1 and 3 of the interest for this study, see Supplementary Material for more details). By such assignment of Li vibrations to the respective IAE regions, we virtually define “*the vibrations of IAE”* as the collective vibrations of the corresponding Li atoms.

We then introduce the IAE3 selectivity, defined as $S_3 = PR_3 / (PR_1 + PR_3)$, which measures the relative contribution of Li atom displacement near IAE3 or the preference of Li vibrations for IAE3. **FIG. 4**(f) shows the mean $\lambda_{\mathbf{q},\nu}$ within $S_3$ bins. Across 33,597 sampled points, $\lambda_{\mathbf{q},\nu}$ enerally increases with $S_3$, with a Spearman correlation coefficient of 0.40. This suggests that stronger EPC tends to be associated more with Li vibrations near the connected IAE3 regions (vibrations of IAE3), instead of the highly localized IAE1 regions. The strongest-coupled mode has a PR of 0.0036, and 0.1752 for IAE1 and IAE3 respectively, corresponding to 49 times selectivity near IAE3. This preference is further supported by displacement decompositions, variations in the distance thresholds, and comparisons of additional phonon modes (**FIG. S9**, **Table S2**).

We classify each phonon mode into IAE3-dominant and IAE1-dominant mode based on their $S_3$ value, i.e., $S_3 > 0.5$ and $S_3 < 0.5$, respectively. To assess the effect of frequency, the mean $\lambda_{\mathbf{q},\nu}$ of IAE1- and IAE3-dominant modes within the same frequency intervals is compared [**FIG. 4**(i)]. The low-frequency IAE-3 dominant modes have a higher mean $\lambda_{\mathbf{q},\nu}$ than that of low-frequency IAE1-dominant modes. The preference of Li vibrations for IAE3 therefore persists when phonon frequencies are comparable, linking enhanced EPC to atomic vibration surrounding the more connected interstitial regions.

We investigated the pressure dependence of superconductivity and whether pressure could modulate vibrations surrounding the connected IAE3 regions. **FIG. 4**(h) shows superconductivity of C2/m $Li_6S$ at various pressures. Upon compression from 30 to 90 GPa, $\lambda$ increases from 0.57 to 0.93, with a $T_C$ enhancement from 6.3 K to 24.6 K. At the intermediate pressure of 50 and 70 GPa, $T_C$ reaches 10.6 K and 16.9 K respectively. **FIG. 4**(h) also suggests that the $T_C$ increase is mostly contributed by enhanced EPC strength but not phonon hardening ($\omega_{log}$) (Eq. S2). Furthermore, to separate the effects of EPC strength and phonon hardening, we recalculated $T_C$ at various pressures using Allen-Dynes expression with the $\omega_{log}$ fixed at 30 GPa. This gives $T_C$ = 9.4 K, 14.5 K and 21.0 K for 50 GPa, 70 GPa and 90 GPa respectively, reproduce most of the pressure-induced increase in $T_C$. These results indicate that the enhanced EPC accounts for most of the pressure-enhanced superconductivity. The contributions to total $\lambda$ from low, mid-, and high-frequency phonon modes at various pressures are similar to that at 50 GPa (**FIG. S10**).

One can further observe the pronounced pressure-induced changes of EPC in acoustic branches. The phonon curves of C2/m $Li_6S$ at 30, 50,70 and 90 GPa are highlighted with the mode-resolved EPC, showing a gradual strengthening over multiple acoustic modes, especially along $\Gamma$-C direction and around the $M_2$ and A points (**FIG. S10**). A particular case occurs in the two transverse acoustic (TA) modes at $M_2$. From 30 to 90 GPa, as shown in **Table 2**, the TA1 is soften from 3.95 to 2.91 THz, while for TA2 the frequency drops from 4.26 to 3.58 THz. The corresponding $\lambda_{\mathbf{q},\nu}$ increases accordingly by 1.19 and 0.53 for TA1 and TA2, respectively. Eigenvector analysis shows that both TA modes are IAE3-dominant, exhibiting preferential Li vibrations near IAE3 at all three pressures examined, given that $S_3 > 0.5$. Interestingly, the mean $S_3$ of the two modes gradually increases from 0.69 at 30 GPa to 0.76 at 90 GPa. Altogether, these imply that pressure enhances EPC by the softening of phonon modes involving Li vibrations surrounding the connected IAE3 regions, therefore contributing to the increase in $T_C$.

**Table 2**. The frequencies, EPC parameters, and mean $S_3$ of the two TA modes at $M_2$ point for C2/m $Li_6S$ at various pressures.

| $p$ | $\nu$ | $\omega$ [THz] | $\lambda_{\mathbf{q},\nu}$ | Mean $S_3$ | $T_C$ [K] |
| --- | --- | --- | --- | --- | --- |
| 30 | TA1 | 3.95 | 0.15 | 0.69 | 6.3 |
| | TA2 | 4.26 | 0.18 | | |
| 50 | TA1 | 4.07 | 0.31 | 0.72 | 10.6 |
| | TA2 | 4.29 | 0.30 | | |
| 70 | TA1 | 3.81 | 0.53 | 0.73 | 16.9 |
| | TA2 | 3.91 | 0.40 | | |
| 90 | TA1 | 2.91 | 1.34 | 0.76 | 24.6 |
| | TA2 | 3.58 | 0.71 | | |

## F. Basin-integrated Local Density of Electronic States

To further analyze the role of IAEs in C2/m $Li_6S$, we integrated $k$-resolved local density of states over the Li, S and IAE basins following Bader charge partition, or B-iLDOS, denoted by $\Delta_{nk}(\Omega_A)$. At 50 GPa, the mean $\lambda$ over electronic states within ±0.1 eV from $E_F$ is 0.64, consistent with the total EPC parameter $\lambda$ of 0.65. The IAE basins exhibit the largest mean $\Delta_{nk}(\Omega_{IAE})$ value of 0.441, followed by Li (0.319) and S (0.240) basins. **FIG. 5** shows a distinct correlation between the state-resolved EPC strength and B-iLDOS of three basins. Both $\Delta_{nk}(\Omega_{Li})$ and $\Delta_{nk}(\Omega_{IAE})$ correlate positively with the corresponding EPC strength at band $n$ and state $k$ ($\lambda_{nk}$), with Pearson correlation coefficients of 0.61 and 0.35, respectively. Conversely, $\Delta_{nk}(\Omega_S)$ has a negative correlation with $\lambda_{nk}$ showing a Pearson correlation of −0.43. This correlation remains with various energy windows of 0.3, 0.2, and 0.05 eV around $E_F$ (**FIG. S11**). Strongly coupled states ($\lambda_{nk} > 1$) are substantially contributed from Li and IAE basins, with mean B-iLDOS values of 0.33 and 0.46, respectively.

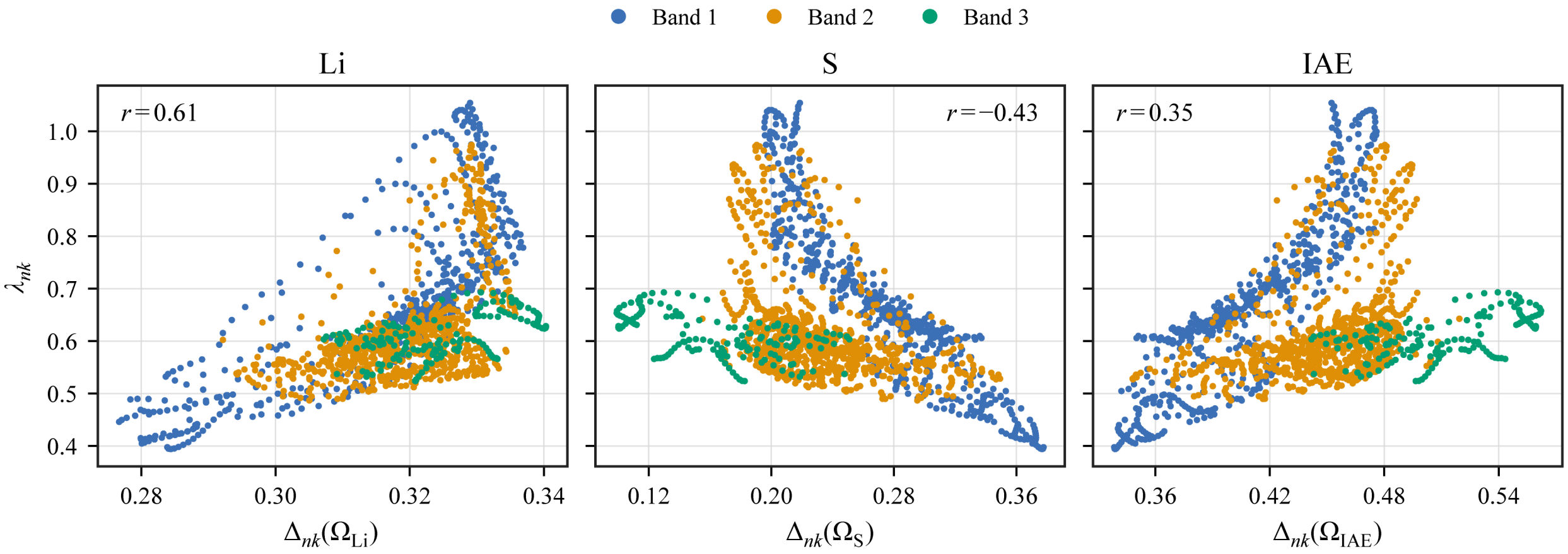

**FIG. 5**. The correlation between state-resolved EPC parameter $\lambda_{nk}$ and B-iLDOS, $\Delta_{nk}(\Omega_A)$,of Li, S and IAE basin in C2/m $Li_6S$ at 50 GPa. Each point denotes one Bloch eigenstate within 0.1 eV above or below $E_F$. Each scatterplot includes all sampled $k$ points in the Brillouin zone.

To examine the band dependence of the correlation between B-iLDOS and EPC strength, FS states are resolved into three bands crossing $E_F$ (**FIG. S6**). Band 1 exhibits strong positive correlation between $\lambda_{nk}$ and both $\Delta_{nk}(\Omega_{Li})$ and $\Delta_{nk}(\Omega_{IAE})$, with Pearson correlations of 0.77 and 0.88, respectively. In contrast, $\Delta_{nk}(\Omega_S)$ is negatively correlated with $\lambda_{nk}$ with a Pearson correlation coefficient of −0.92, implying a hindering effect on coupling. These correlations are weaker in band 2 and band 3 (**Table S3**). The distribution of EPC strengths also varied across the three bands. All sampled states with $\lambda_{nk} > 1.0$ belonged to band 1, whereas the max $\lambda_{nk}$ in band 3 is approximately 0.69. We compared B-iLDOS in band 1 and 3 at comparable EPC strength, e.g., $\lambda_{nk} = 0.69$: These states in band 3 demonstrates a larger $\Delta_{nk}(\Omega_{\mathrm{IAE}})$ than their counterparts in band 1 (0.53 vs. 0.42). Conversely, their $\Delta_{nk}(\Omega_{\mathrm{S}})$ was smaller (0.13 vs 0.25). Thus, electronic states with comparable EPC strength can exhibit distinct B-iLDOS distributions across bands.

To determine the contribution of inequivalent interstitial regions to EPC, the $\Delta_{nk}(\Omega_{\mathrm{IAE}})$ is further decomposed into three symmetry-inequivalent IAE sites. These sites are the three Wyckoff positions of IAEs as shown in **FIG. 2**(g) (See **FIG. S12** for more detailed partition). **FIG. 6**(a) examines the band-resolved correlation between $\lambda_{nk}$ and $\Delta_{nk}(\Omega_{\mathrm{A}})$ of the three IAE basins. The $\lambda_{nk}$ is found to be negatively correlated with $\Delta_{nk}(\Omega_{\mathrm{IAE1}})$ with a Pearson correlation coefficient $r = -0.64$, however, positively with $\Delta_{nk}(\Omega_{\mathrm{IAE3}})$, giving $r = 0.70$. In contrast, $\Delta_{nk}(\Omega_{\mathrm{IAE2}})$ shows a negligible correlation with $\lambda_{nk}$ ($r \approx 0$). The opposing trend for IAE1 and IAE3 persist across all three bands and are particularly evident in band 1, where $r = -0.96$ and 0.90, respectively. These contrasting correlations align with the distinct coordination environment and spatial connectivity of interstitial regions. IAE1 is characterized by cage-like, octahedral coordination while IAE3 has a connected topology with relatively anisotropic coordination. The strong-EPC electronic states preferentially occupy more connected IAE sites, whereas the weak-EPC states tend to localize in isolated 0D cages. The localized IAE1 and connected IAE3 cancels each other when aggregating all interstitial regions, accounting for the weaker overall correlation between the total IAE $\Delta_{nk}(\Omega_{\mathrm{IAE}})$ and $\lambda_{nk}$.

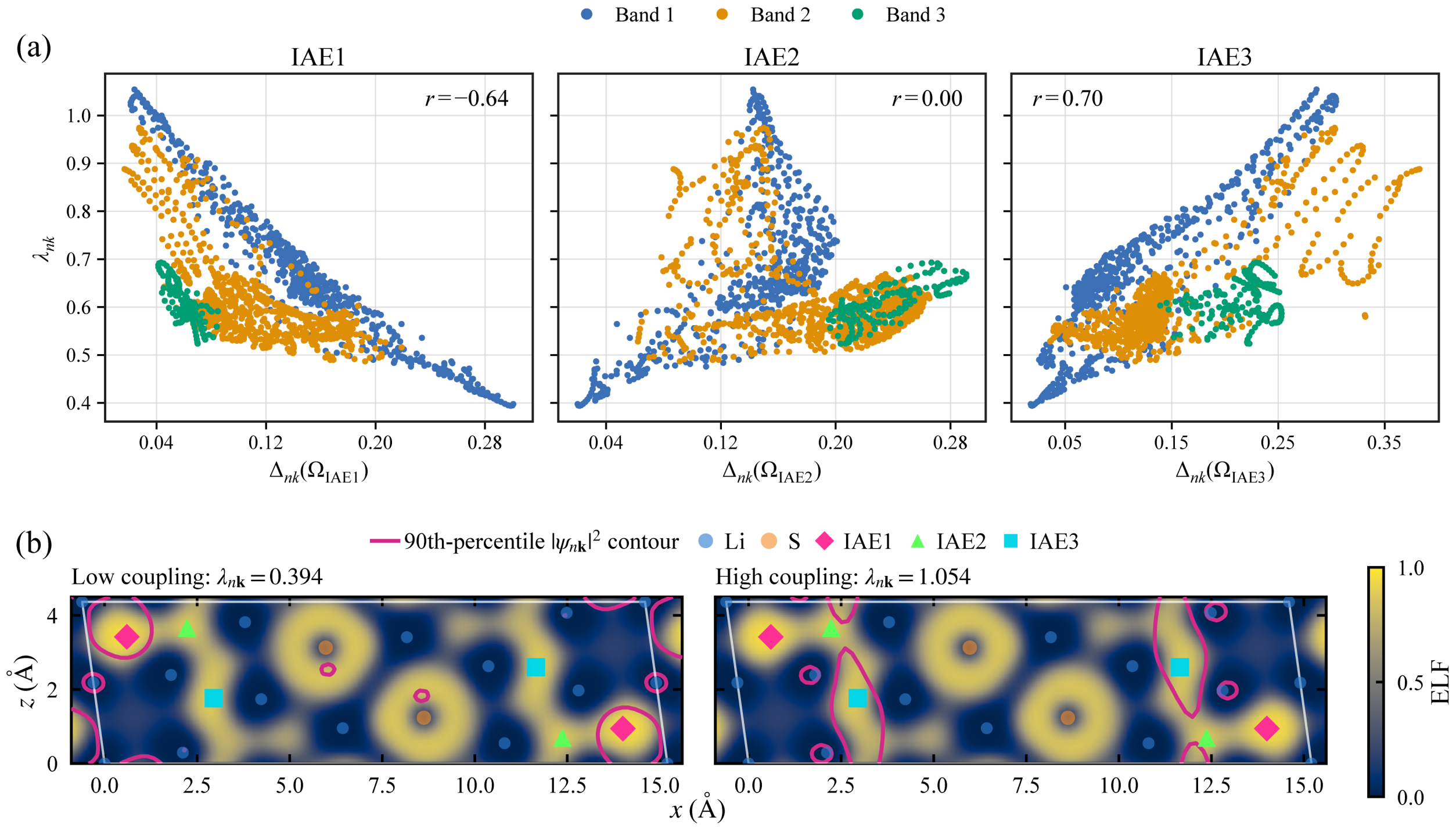

**FIG. 6**. (a) Band-resolved correlation between state-resolved EPC parameter $\lambda_{nk}$ and B-iLDOS of three distinct IAE basins in C2/m $Li_6S$ at 50 GPa. The three IAE centers are defined by the Wyckoff position. (b) the real space distribution of $|\psi_{nk}|^2$ of two electronic states with high and low $\lambda_{nk}$ in (010) plane with ELF background. The magenta line defines the contour of the $90^{th}$ percentile $|\psi_{nk}|^2$ value. The blue and orange sphere represent Li, S atoms on the plane respectively. Diamond, triangle and square represent IAE1, IAE2 and IAE3 respectively.

The contrast is further illustrated directly by the real space probability density distribution of the strongest- and weakest-EPC electronic states, as shown in [**FIG. 6**(b)]. Both states are from band 1 and have $\lambda_{nk} = 1.05$ and 0.39, respectively. Remarkably, for the strongest-EPC state, the two symmetry-equivalent IAE3 basins account for 28.6% of the integrated probability density $|\psi_{nk}|^2$ compared with only 2.4% in IAE1. In sharp contrast, the weakest-EPC state is concentrated primarily in IAE1, accounts for 29.9%, whereas IAE3 only accounts for 1.9%. These two electronic states with extreme coupling strength illustrates distinct spatial distributions of electronic probability density around localized IAE1 and connected IAE3.

This electronic state selectivity is consistent with the preference of the vibrations of strong-EPC phonon modes, which favour Li vibrations around IAE3 rather than IAE1. For C2/m $Li_6S$, strong-EPC states are associated with connected IAE regions rather than localized cages, providing state-resolved evidence that IAE spatial topology can influence electronic states relevant to superconductivity. This observation is consistent with previous studies of Li-rich superconducting electrides, in which highly localized interstitial states are related to weak EPC and enhanced connectivity of IAEs was proposed to promote stronger coupling [6,46]. Our results largely extend this observation by quantitatively resolving the opposing contributions of inequivalent interstitial regions. Nevertheless, IAE connectivity alone does not determine the magnitude of $\lambda$.

Our findings suggest that tuning the spatial distribution of interstitial electronic states may offer a route to enhance superconductivity in electrides. Chemical doping could potentially modify the local electronic environment, redistribute charges among various interstitial regions and adjust the associated $\Delta_{nk}(\Omega_{\mathrm{IAE}})$. Whether such doping can ultimately raise $T_{\mathrm{C}}$ warrants future investigations.

# IV. CONCLUSIONS

We searched Li-rich sulfide phases at pressures up to 100 GPa employing first principles crystal structure prediction. Several novel electride-like phases are identified including $Li_3S$, $Li_4S$, $Li_5S$, $Li_6S$ and $Li_7S$, exhibiting diverse spatial topology of interstitial anionic electrons. Several phases are predicted to have phonon-mediated superconductivity. The calculated $T_{\mathrm{C}}$ of $Pmn2_1$ $Li_5S$ reaches 1.2 K at ambient pressure and 10.6 K for that of C2/m $Li_6S$ at 50 GPa, which enhances to 24.6 K at 90 GPa. This pressure-induced enhancement arises from strengthened EPC parameter, accompanied by pronounced softening of transverse acoustic modes involving Li vibrations near connected interstitial regions. The state- and mode-resolved analyses reveal spatial selectivity of strong-EPC electronic states and phonon modes in C2/m $Li_6S$. We found a correlation between local EPC parameter $\lambda_{nk}$ and $k$-resolved local density of states integrated over Li, S and IAE basins. The $\lambda_{nk}$ correlates positively with the integrated local density of electronic states in connected IAE regions and negatively with that in isolated cages. Consistently, strongly coupled phonon modes preferentially involve Li vibrations surrounding the connected IAE regions. These findings emphasize the significance of IAE spatial connectivity in understanding EPC strength in electrides. These results extend the predicted Li-S electride superconductors into low and moderate pressures and highlight the spatial connectivity of IAEs as a potential criterion for tuning superconductivity in electrides.

# ACKNOWLEDGMENTS

This project is supported by the National Research Foundation, Singapore under its AI Singapore Programme (AISG Award No: AISG3-RP-2022-028). K.H. also acknowledges funding from the MAT-GDT Program at A*STAR via the AME Programmatic Fund by the Agency for Science, Technology and Research under Grant No. M24N4b0034. The computational work of DFT calculations for this article was performed on resources of the National Supercomputing Centre, Singapore (https://www.nscc.sg) under Project No. 12003663 and Khompute servers in the research group.

# AUTHOR DECLARATIONS

## Conflict of Interest

The authors have no conflicts to disclose.

## Author Contributions

**Qiuzaicheng Tian:** Conceptualization (equal); Data curation (lead); Formal analysis (lead); Investigation (lead); Methodology (lead); Validation (lead); Visualization (lead); Writing – original draft (lead); Writing – review & editing (equal). **Wei Nong:** Supervision (equal); Conceptualization (equal); Data curation (supporting); Formal analysis (supporting); Investigation (supporting); Methodology (supporting); Validation (supporting); Visualization (supporting); Writing – original draft (equal); Writing – review & editing (equal). **Kostya S. Novoselov:** Funding acquisition (supporting); Supervision (supporting); Formal analysis (supporting); Writing – original draft (supporting); Writing – review & editing (supporting). **Kedar Hippalgaonkar:** Funding acquisition (lead); Project administration (lead); Resources (lead); Supervision (equal); Formal analysis (supporting); Writing – original draft (supporting); Writing – review & editing (supporting).

# DATA AVAILABILITY

The data that support the findings of this study are available from the corresponding authors upon reasonable request.

# Supplementary Materials for "Correlation of Electron-phonon Coupling Strength with Interstitial Anionic Electrons in Li-S Superconducting Electrides under Pressure"

Qiuzaicheng Tian,[1] Wei Nong,[1,*] Kostya S. Novoselov[2] and Kedar Hippalgaonkar[1,2†]

[1] School of Materials Science and Engineering, Nanyang Technological University, 50 Nanyang Avenue, Singapore 639798, Singapore
[2] Institute for Functional Intelligent Materials, National University of Singapore, Singapore, Singapore
*Contact author: wei.nong@ntu.edu.sg
†Contact author: kedar@ntu.edu.sg

## 1. Computational Details

### 1.1 Crystal structure prediction

The crystal structure prediction is based on the global minimization of energy within the potential energy surface integrating first-principles calculations with particle swarm optimization as implemented in CALYPSO (Crystal structure AnaLYsis by Particle Swarm Optimization) method [1,2]. The structures of the Li-rich stoichiometries $Li_xS$ (x = 2 - 7) were searched with a maximum of 8 formula units per cell at ambient pressure, 20, 50 and 100 GPa. In the first iteration, random structures with certain space group are generated based on the respective crystallographic symmetry operation. Local optimization are done through Vienna *ab initio* package (VASP) using conjugate gradients method [3–7] and completes when the total energy change becomes smaller than $5 \times 10^{-5}$ eV per cell. The structures from the first generation is ordered and 60% of lower energy structures are used to build subsequent generation structures while 40% of the structures in the new generation are randomly generated to ensure the balance between exploitation and exploration. In most cases, structural screening for each calculation was stopped after computing 20 – 30 generations, equivalent of 800 – 1200 structures.

### 1.2 Thermodynamic stability and dynamic stability

To further analyze promising structures identified by CALYPSO, several structures with lowest total energies are selected and optimized using the density functional theory within the Perdew-Burke-Ernzerhof (PBE) exchange-correlation functional [4,8] as implemented in the VASP code [7]. The cut-off energy for the expansion of wavefunction into plane waves is set to 520 eV for all calculations, and the Monkhorst-Pack *k*-mesh [9] with a spacing of 0.15 $Å^{-1}$ in reciprocal space is employed. This usually gives an energy convergence well below 1 meV per cell. The electron-ion interaction is described by the projector augmented-wave (PAW) pseudopotential [10,11] with valence electron configuration of $2s^1$ for lithium and $3s^23p^4$ for sulfur atoms. The formation enthalpy ($\Delta H_f$) per atom is calculated relative to elemental Li and S at each considered pressure according to the equation below:

$$\Delta H_f(Li_xS) = [H(Li_xS) - xH(Li) - H(S)]/(x + 1) \tag{S1}$$

Where H = U + PV is the enthalpy of each composition, U, P, V are internal energy, pressure and volume respectively.

To determine the dynamic stability of each predicted structure, phonon dispersion curves are computed by using the supercell finite displacement method as implemented in the auto-kappa code [12].

The method for identifying the center and projection radius of interstitial anionic electron (IAE) has been mentioned in previous studies; the position of IAE center is evaluated using electron localization function (ELF) and the projection radii is referenced from Bader charge analysis [13,14]. The IAE center coordinate is reinforced by the identification of non-nuclear attractor (NNA) and the associated negative Laplacians at the same position by Critic2 [15].

## 1.3 Phonon-mediated superconductivity

The electron-phonon coupling (EPC) is calculated by the density functional perturbation theory implemented in the EPW module [16–18] within QUANTUM ESPRESSO package [19,20]. We employed the norm-conserving pseudopotential [21] with $1s^22s^1$ and $3s^23p^4$ valence electron of Li and S atoms respectively. The kinetic energy cut-off for wavefunction expansion is set at 80 to 100 Ry depends on the convergence test for each phase. To reliably calculate electron-phonon coupling, dense k-meshes for electronic Brillouin zone integration and q-meshes for evaluating phonon modes are needed. Dependent on lattice parameter of predicted structures, different k-meshes and q-meshes are used: 8 x 8 x 8 coarse *k*-meshes, 24 x 24 x 24 fine *k*-meshes and 4 x 4 x 4 *q*-meshes for Pm-3m $Li_3S$ at 100 GPa, 12 x 12 x 12 coarse *k*-meshes , 24 x 24 x 24 fine *k*-meshes and 4 x 4 x 4 *q*-meshes for Cmmm $Li_4S$ at 50 GPa, 12 x 12 x 12 coarse *k*-meshes, , 24 x 24 x 24 fine *k*-meshes and 4 x 4 x 4 *q*-meshes for Imma $Li_4S$ at 100 GPa, 18 x 3 x 18 coarse *k*-meshes, 36 x 6 x 36 fine *k*-meshes and 6 x 1 x 6 *q*-meshes for $Pmn2_1$ $Li_5S$ at ambient pressure, 12 x 12 x 12 coarse *k*-meshes, , 24 x 24 x 24 fine *k*-meshes and 4 x 4 x 4 *q*-meshes for Cmmm $Li_5S$ at 50 GPa, 12 x 8 x 12 coarse *k*-meshes, 36 x 16 x 36 fine *k*-meshes and 4 x 4 x 4 *q*-meshes for Cmmm $Li_5S$ at 100 GPa, 15 x 15 x 12 coarse *k*-meshes, 30 x 30 x 24 fine *k*-meshes and 5 x 5 x 4 *q*-meshes for C2/m $Li_6S$ at 50 GPa, 18 x 12 x 9 coarse *k*-meshes, 36 x 24 x 18 fine *k*-meshes and 6 x 4 x 3 *q*-meshes for P-1 $Li_6S$ at 100 GPa, 8 x 8 x 14 coarse *k*-meshes, 16 x 16 x 28 fine *k*-meshes and 4 x 4 x 7 *q*-meshes for Cmcm $Li_7S$ at 20 GPa. The Fermi surface energy window is set at 0.3 eV for all phases. The state resolved EPC ($\lambda_{n,k}$) data are obtained through EPW as well on the fine electronic mesh with an energy window of 0.3 eV around Fermi level. The mode resolved EPC ($\lambda_{q,v}$) data are obtained by computing electron-phonon self-energy using EPW, both sampling along the high symmetry path and uniformly in Brillouin zone, which uses 10 x 10 x 8 *q*-meshes for C2/m $Li_6S$ and 18 x 3 x18 for $Pmn2_1$ $Li_5S$.

The superconducting transition temperature *T*c is predicted based on Allen-Dynes modified McMillan equation [22,23]:

$$T_c = \frac{\omega_{log}}{1.20} \exp[-\frac{1.04(1+\lambda)}{\lambda-\mu^*(1+0.62\lambda)}] \tag{S2}$$

Here, $\omega_{log}$ is the logarithmic average phonon frequency, $\mu^*$ is the Coulomb pseudopotential ($\mu^*= 0.1$). $\lambda$ is the EPC parameter obtained by:

$$\lambda = 2 \int_0^\infty \frac{\alpha^2F(\omega)}{\omega} d\omega = \frac{1}{N_q} \sum_{q,v} \lambda_{q,v} \tag{S3}$$

$N_q$ is the total number of uniformly sampled q points. The Eliashberg spectral function $\alpha^2F(\omega)$ is computed by

$$\alpha^2F(\omega) = \frac{1}{N(E_f)} \sum_{kq,v} \left|g_{k,k+q,v}\right|^2 \delta(\epsilon_k)\delta(\epsilon_{k+q})\delta(\omega - \omega_{q,v}) \tag{S4}$$

Where $N(E_f)$ is the electronic density of state at $E_f$, $g_{k,k+q,v}$ is the electron-phonon matrix element for scattering an electron from state $k$ to $k + q$ via a phonon mode $v$ with frequency $\omega_{q,v}$.

To investigate the relationship between the spatial distribution of Li vibrations and associated mode-resolved EPC $\lambda_{q,v}$, we further analyzed the phonon eigenvectors of C2/m $Li_6S$ at 50 GPa. A uniform 10 x 10 x 8 *q*-meshes in the electron-phonon self-energy calculation provided 33600 pairs of phonon eigenvectors $u_i(qv)$ and its associated $\lambda_{\boldsymbol{q},v}$. For each mode $(q, v)$, the complex atomic displacement vectors $u_i(qv)$ are normalized over all 14 atoms in the primitive cell according to

$$\sum_{i=1}^{14} |u_i(qv)|^2 = 1.$$

The three symmetry-inequivalent IAE families in C2/m $Li_6S$ are identified by their crystallographic positions [Figs. 2(g) and 6(a) of the main text]. For each IAE type X (X=1,2,3), we define the total coordination number $N_X(R)$ within a cutoff radius R as

$$N_X(R) = \sum_{\alpha \in X} \sum_{j \in Li} H(R - r_{j\alpha})$$

where $\alpha$ represents the symmetry-equivalent IAE centers belonging to family X in the primitive cell, and $j$ represents Li atoms, including their periodic images. Here, $r_{j\alpha} = |r_j - R_\alpha|$ denotes the distance between Li atom $j$ and IAE center $\alpha$, and H is the Heaviside step function.

To quantify the participation of Li atoms surrounding each IAE family in a given phonon mode, we define the participation rate $PR_X$ as the mean normalized squared displacement of Li atoms within the cutoff radius,

$$PR_X(qv, R) = \frac{1}{N_X(R)} \sum_{\alpha \in X} \sum_{j \in Li} H(R - r_{j\alpha}) \left|u_j(qv)\right|^2,$$

Normalization by $N_X(R)$ accounts for differences in coordination number among inequivalent IAE families, allowing a direct comparison of their local vibrational environments. Since the coordination environments of different IAE centers may overlap, a Li atom can contribute to multiple Li–IAE contacts. Consequently, the sum of $PR_X$ over all IAE families is not constrained to unity.

To compare Li vibrations surrounding the isolated IAE1 cages and the connected IAE3 regions, we define the IAE3 selectivity as

$$S_3(qv) = \frac{PR_3(qv, R)}{PR_1(qv, R) + PR_3(qv, R)},$$

The dimensionless quantity $S_3$ ranges from 0 to 1. A value of $S_3 = 0.5$ corresponds to equal mean squared Li displacements around IAE1 and IAE3. Values above and below 0.5 indicate preferential Li vibrations near IAE3 and IAE1, respectively. IAE2 is excluded from this pairwise comparison to focus on the spatial connectivity of IAE1 and IAE3. Thus, $S_3$ characterizes the relative spatial preference of Li vibrations within these two interstitial environments.

Unless otherwise specified, we adopt a cutoff radius of R=2.2 Å, encompassing six, seven, and seven Li neighbors per IAE1, IAE2, and IAE3 center, respectively. With two symmetry-equivalent centers per family, the corresponding values of $N_1$, $N_2$, and $N_3$ are 12, 14, and 14, respectively. The explicit dependence of $PR_X$ and $S_3$ on R is omitted hereafter for brevity.

The three translational acoustic modes at Γ are excluded from the statistical analysis, leaving 33,597 phonon modes. To assess the robustness of the observed correlation between $S_3$ and $\lambda_{q,v}$, we repeated the analysis using cutoff radii (R) of 2.0 and 2.4 Å. We additionally considered an alternative nearest-IAE assignment, in which each Li atom is assigned exclusively to its nearest IAE center.

## 1.4 Basin-integrated band- and k-resolved local density of states (B-iLDOS)

The real space contribution of Li, S and IAE regions are quantified by integrating the k-resolved local density of states Bloch eigenstate over a fixed Bader partition (B-iLDOS, or $\Delta_{n,k}$) based on the zero-flux surface of charge density. The grid-based Bader analysis is applied to Gaussian cube charge density appended by IAE centers identified previously, this generates a volumetric grid file where each grid point is assigned to a specific atom, forming atom-based basins for all subsequent integrations. In C2/m $Li_6S$, 18008 individual states are recorded with explicit coordinate and energy, equivalent of 14906 unique k points which are reconstructed through NSCF calculation. Each state is then associated with a band at the identical k point based on the energy with median matching error of 1.7 meV. For any Bloch eigenstate $\psi_{n,k}(r)$ with energy $\epsilon_{n,k}$, the correlation between B-iLDOS, LDOS, and DOS is given as

$$\Delta_{n,k}(\Omega_A, \epsilon) = \sum\nolimits_{r \in \Omega_A} \left|\psi_{n,k}(r)\right|^2 \delta(\epsilon - \epsilon_{n,\mathbf{k}})$$

$$LDOS(r, \epsilon) = \sum_{n,k} \left|\psi_{n,k}(r)\right|^2 \delta(\epsilon - \epsilon_{n,\mathbf{k}})$$

$$DOS(E) = \int LDOS(r, \varepsilon) \, dr$$

where $\Omega_A$ is the volumetric basin assigned to region A (Li, S or IAE); $\delta(\epsilon - \epsilon_{n,\mathbf{k}})$ is the Dirac delta function; $n$ denote the electronic band index, and $\mathbf{r}$ is the real space coordinate. Here, the electronic states at the Fermi level are of interest, so $\epsilon = E_{\mathrm{F}}$ is set. A Heaviside step function, $H(\sigma - \left|E_{\mathrm{F}} - \epsilon_{n,\mathbf{k}}\right|)$ is employed to approximate the Dirac delta function such that the states near Fermi level (within $\pm\ \sigma$ eV) were selected. The normalization of Bloch eigenstate over the real space guarantees that

$$\sum_{A} \Delta_{n,k}(\Omega_A, \epsilon) = 1$$

# 2. Supplemental Figures

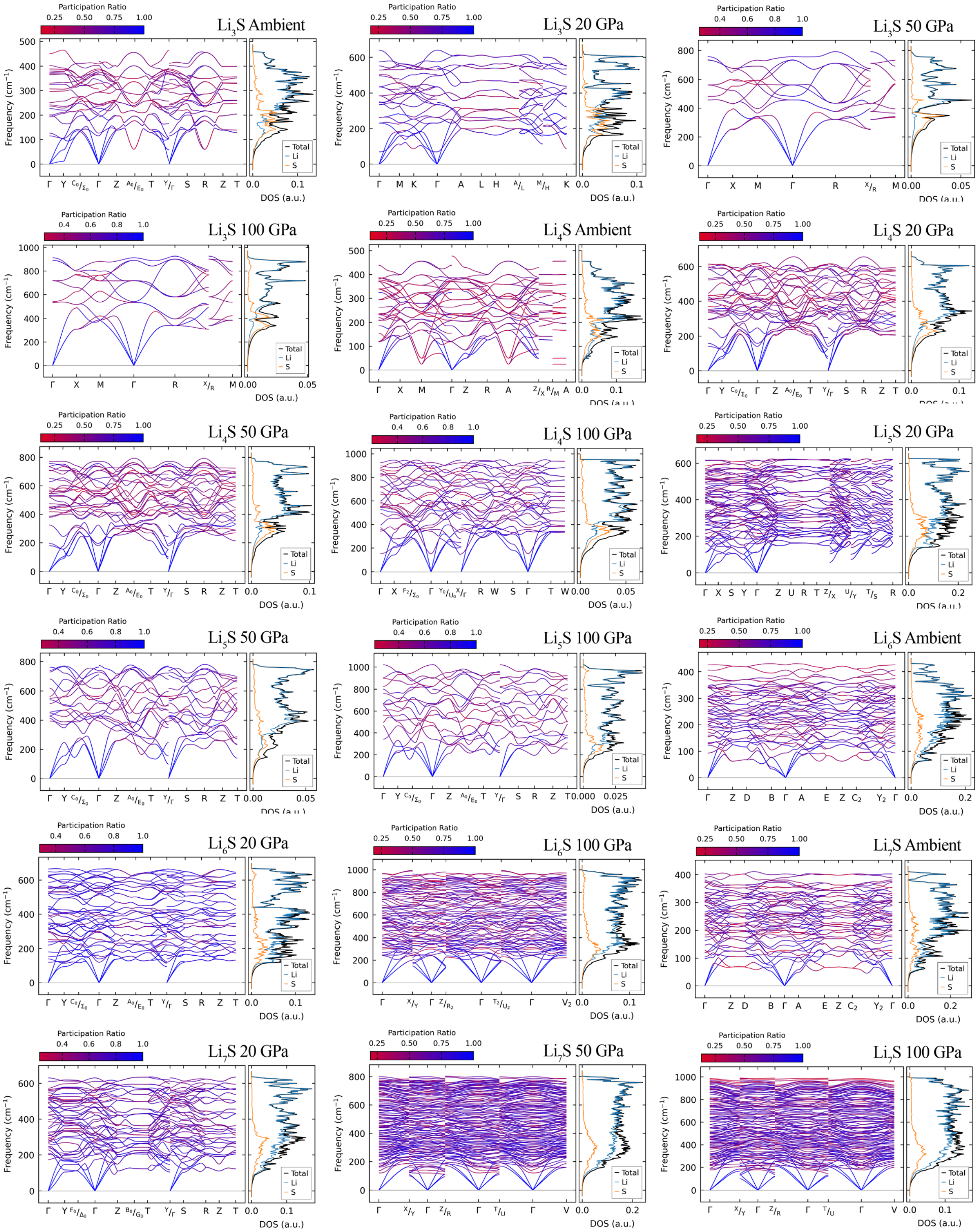

FIG. S1. Auto-kappa calculated phonon dispersion curve highlighted by atomic participation ration and atom-resolved phonon density of state of predicted Cmcm $Li_3S$ at ambient pressure, $P6_3/m$ $Li_3S$ at 20 GPa, Pm-3m $Li_3S$ at 50 and 100 GPa, P4/nmm $Li_4S$ at ambient pressure, Cmmm $Li_4S$ at 20 and 50 GPa, Imma $Li_4S$ at 100 GPa, Pmca $Li_5S$ at 20

GPa, Cmmm $Li_5S$ at 50 and 100 GPa, $P2_1/m$ $Li_6S$ at ambient pressure, Ccce $Li_6S$ at 20 GPa, P-1 $Li_6S$ at 100 GPa, $P2_1/m$ $Li_7S$ at ambient pressure, Cmcm $Li_7S$ at 20 GPa, P-1 $Li_7S$ at 50 and 100 GPa.

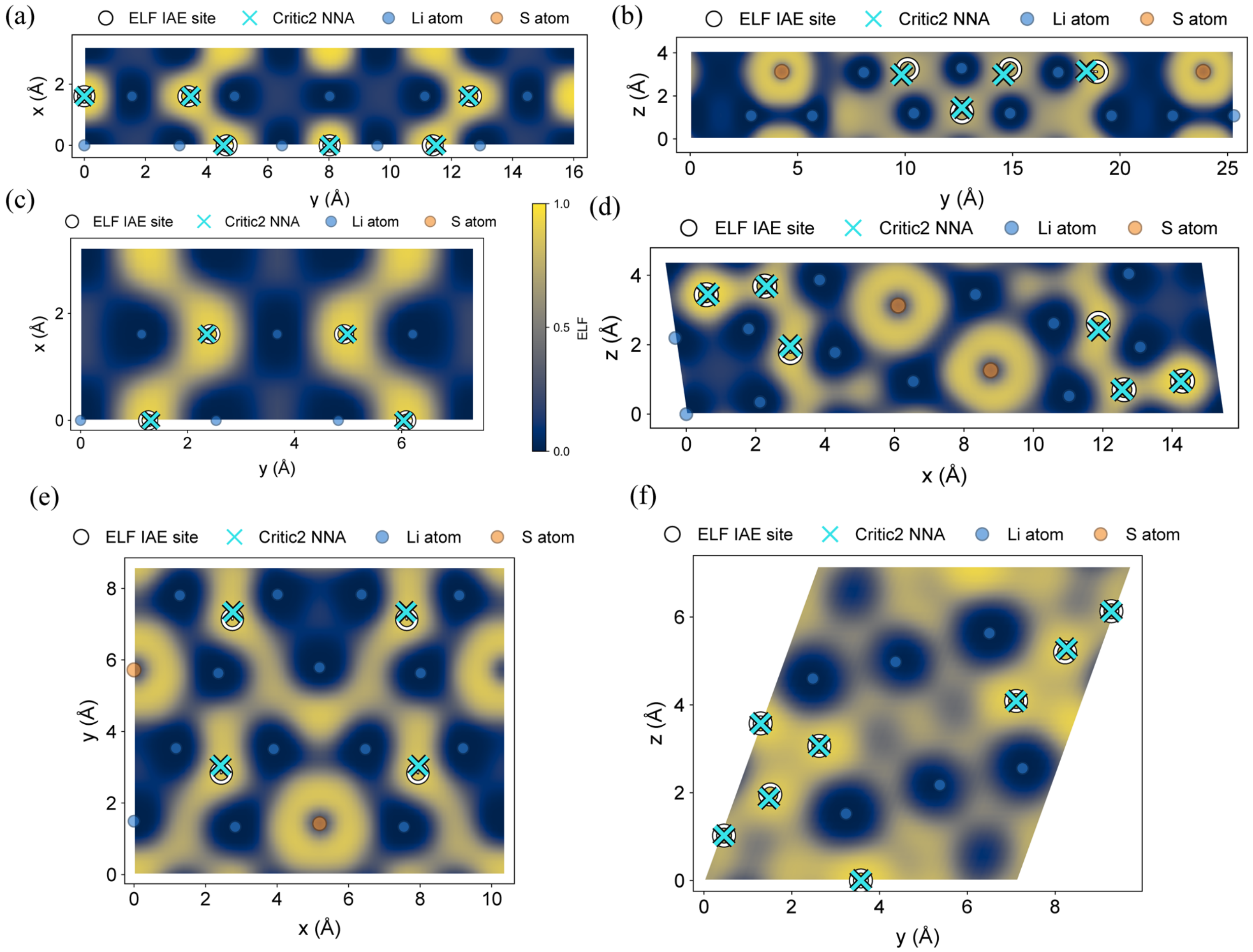

FIG. S2. IAE center positions identified by both electron localization function and non-nuclear attractor (NNA) using Critic2 in selected phases. (a) Cmmm $Li_4S$ at 50 GPa, (b) $Pmn2_1$ $Li_5S$ at ambient pressure, (c) Cmmm $Li_5S$ at 20 GPa, (d) C2/m $Li_6S$ at 50 GPa, (e) Cmcm $Li_7S$ at 20 GPa and (f) P-1 $Li_7S$ at 100 GPa. For readability, IAE sites that are at most 0.5 Å out of the selected plane is projected onto the same ELF slice. The median distance between IAE sites identified by ELF and NNA among all phases are 0.07 Å. All NNA sites are classified as (-3, 3) type critical points.

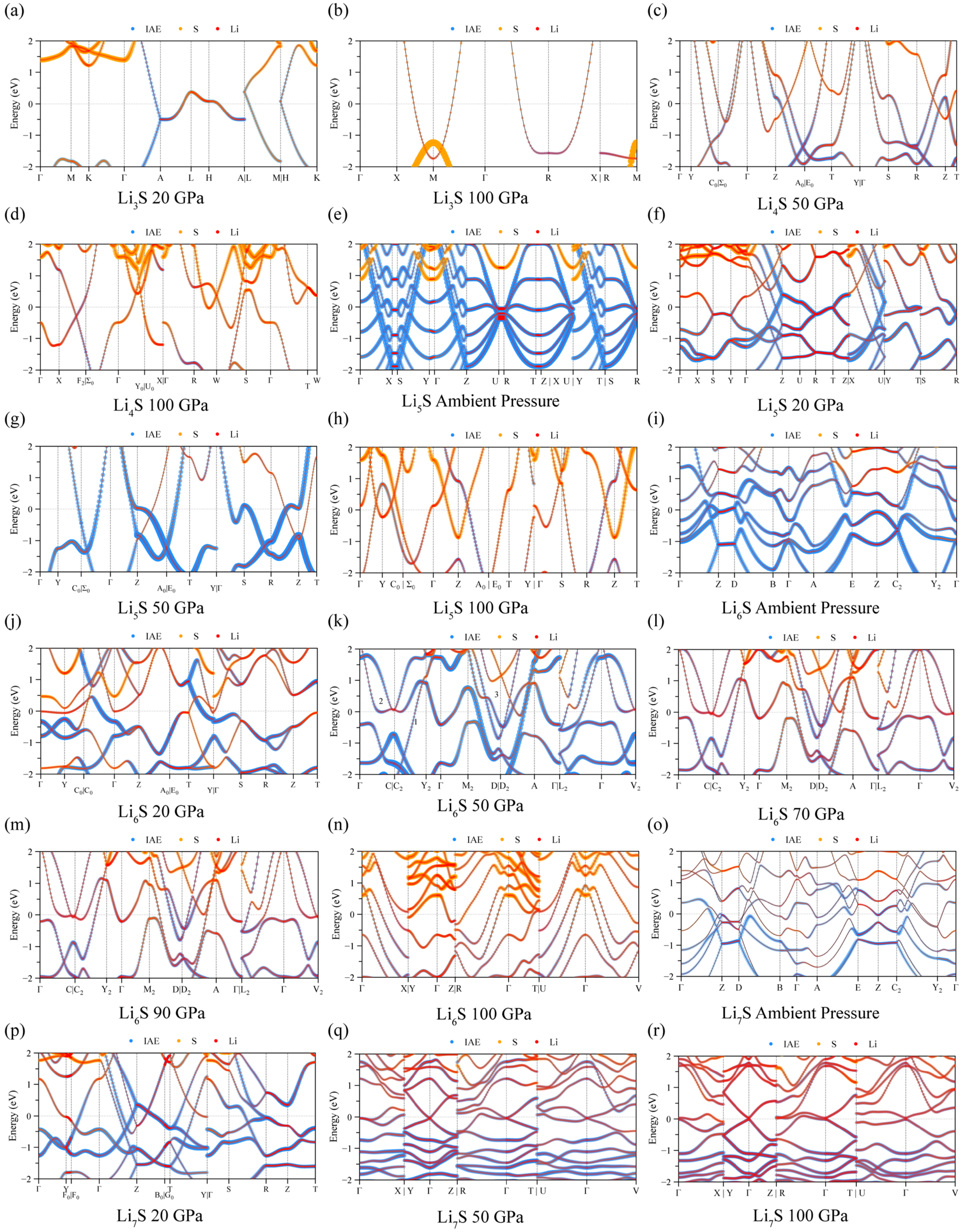

FIG. S3. Projected electronic band structure near Fermi level along high symmetry path of $Li_3S$ at (a) 20 GPa, (b) 100 GPa; $Li_4S$ at (c) 50 GPa, (d) 100 GPa; $Li_5S$ at (e) ambient pressure, (f) 20 GPa, (g) 50 GPa, (h) 100 GPa; $Li_6S$ at (i) ambient pressure, (j) 20 GPa, (k) 50 GPa, (l) 70 GPa, (m) 90 GPa, (n) 100 GPa, and $Li_7S$ at (o) ambient pressure, (p) 20 GPa, (q) 50 GPa and (r) 100 GPa.

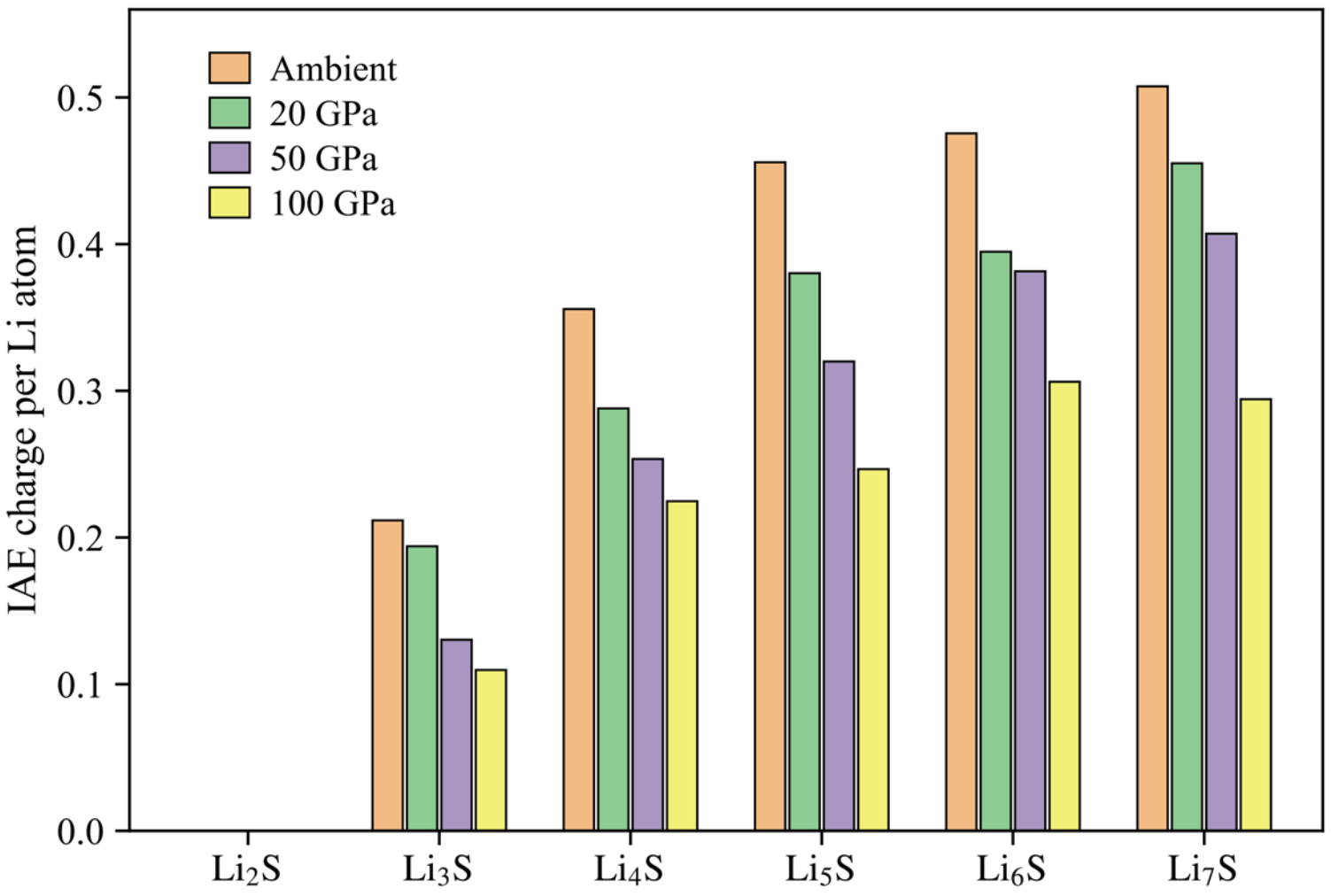

FIG. S4. The pressure and composition dependence of IAE Bader charge per Li atom across investigated compositions.

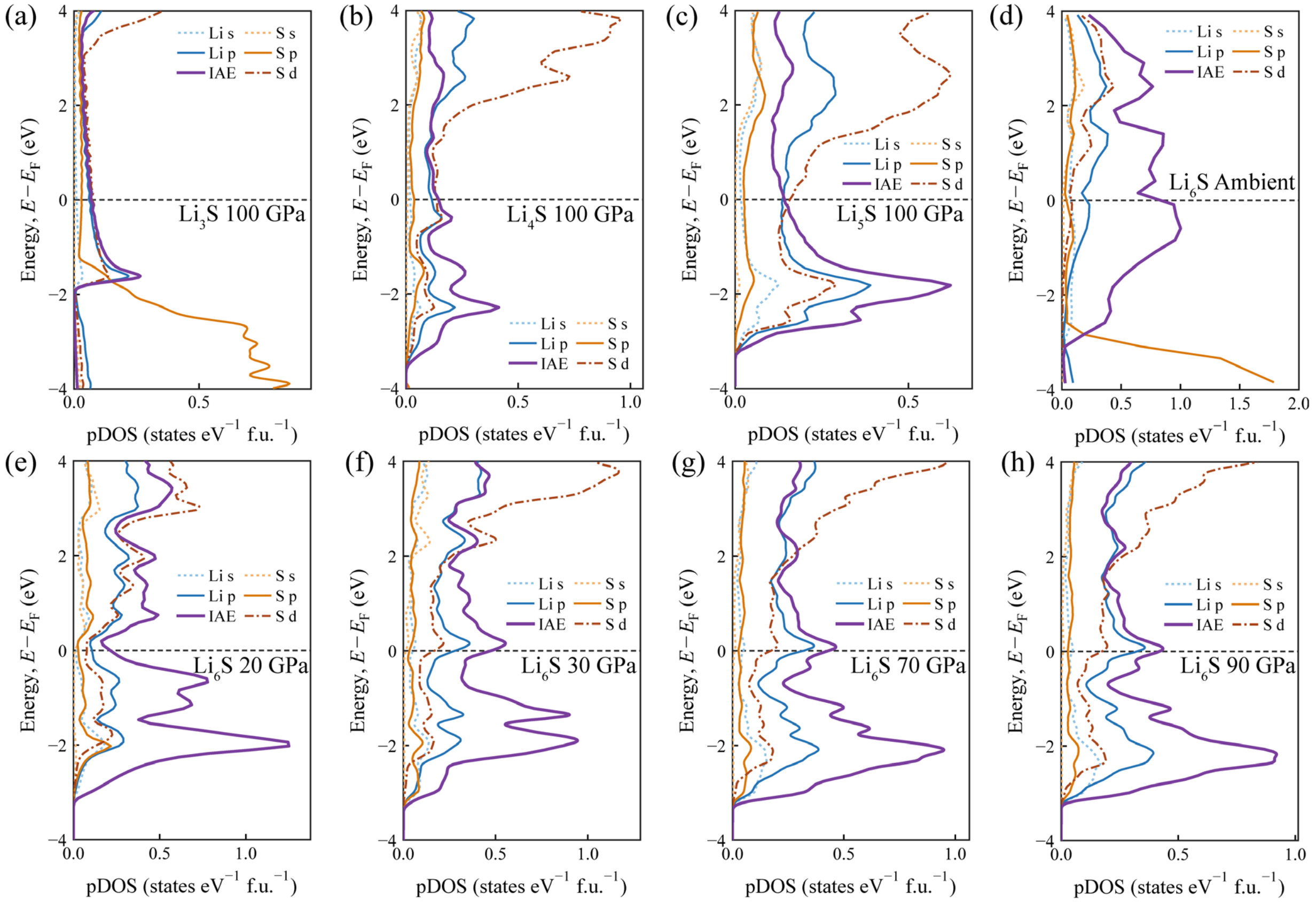

FIG. S5. Projected DOS states per f.u. of (a) Pm-3m $Li_3S$ at 100 GPa, (b) Imma $Li_4S$ at 100 GPa, (c) Cmmm $Li_5S$ at 100 GPa, (d) $P2_1/m$ $Li_6S$ at ambient pressure, (e) Ccce $Li_6S$ at 20 GPa (f) C2/m $Li_6S$ at 30 GPa, (g) C2/m $Li_6S$ at 70 GPa, and (h) C2/m $Li_6S$ at 90 GPa.

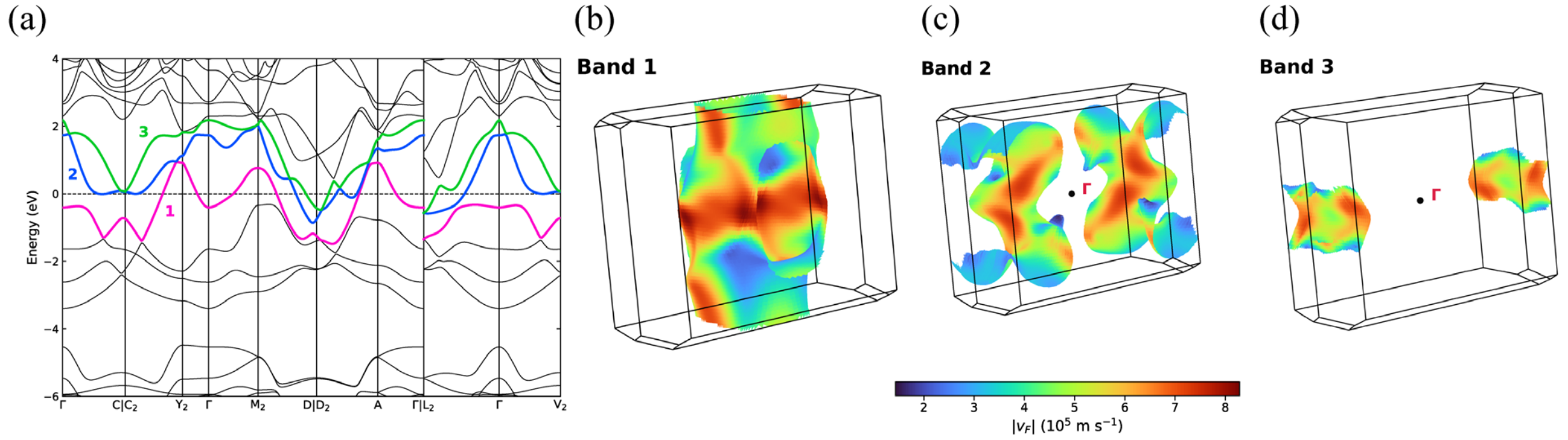

FIG. S6. Decomposed Fermi surfaces corresponding to bands crossing Fermi level of C2/m $Li_6S$ at 50 GPa.

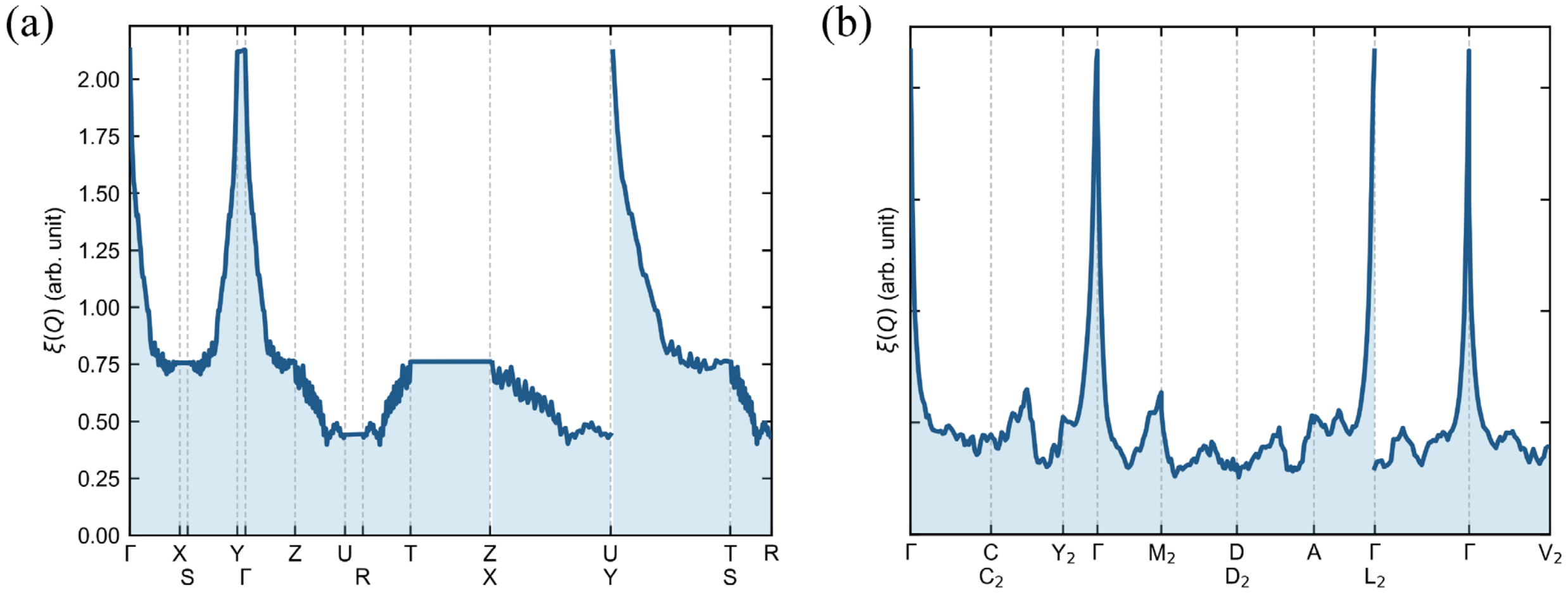

FIG. S7. The Fermi surface nesting functions along high symmetry path of (a) $Pmn2_1$ $Li_5S$ at ambient pressure and (b) C2/m $Li_6S$ at 50 GPa.

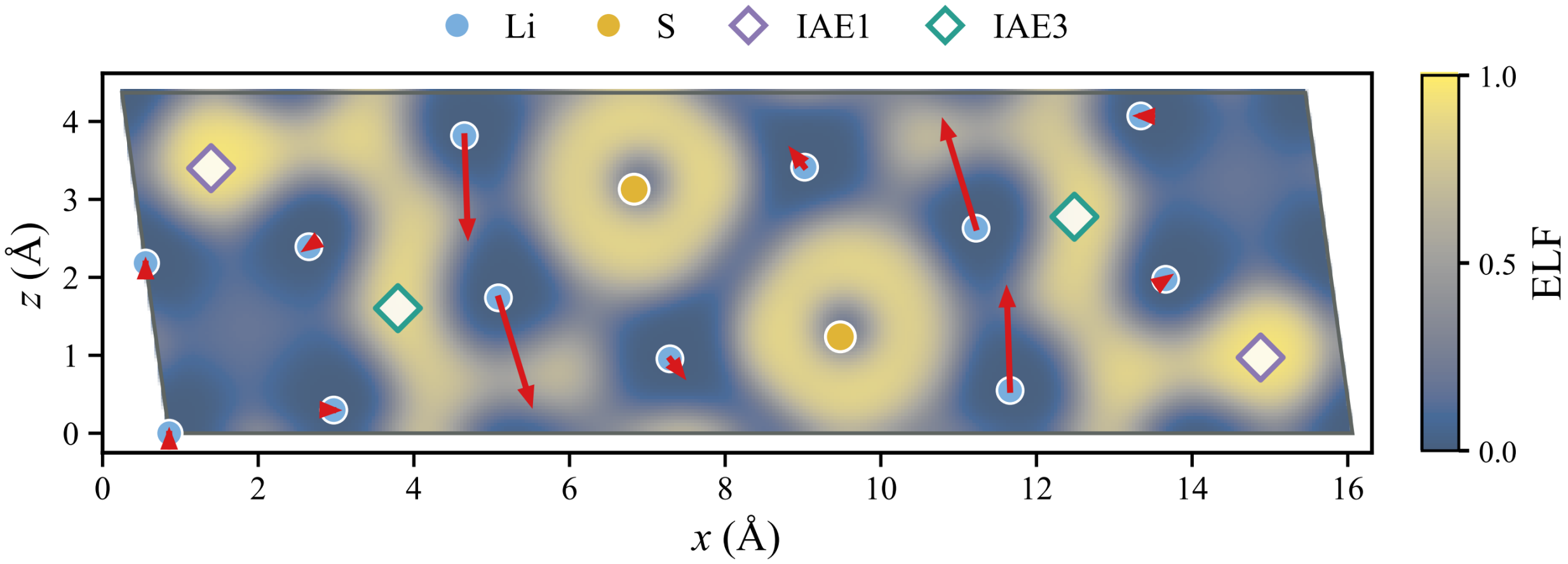

FIG. S8. Phonon vibration mode of the largest mode-resolved EPC mode in (010) plane with the ELF map in the background matching the atomic positions in $Li_6S$ at 50 GPa. The length of the arrow denotes the normalized eigenvector amplitude

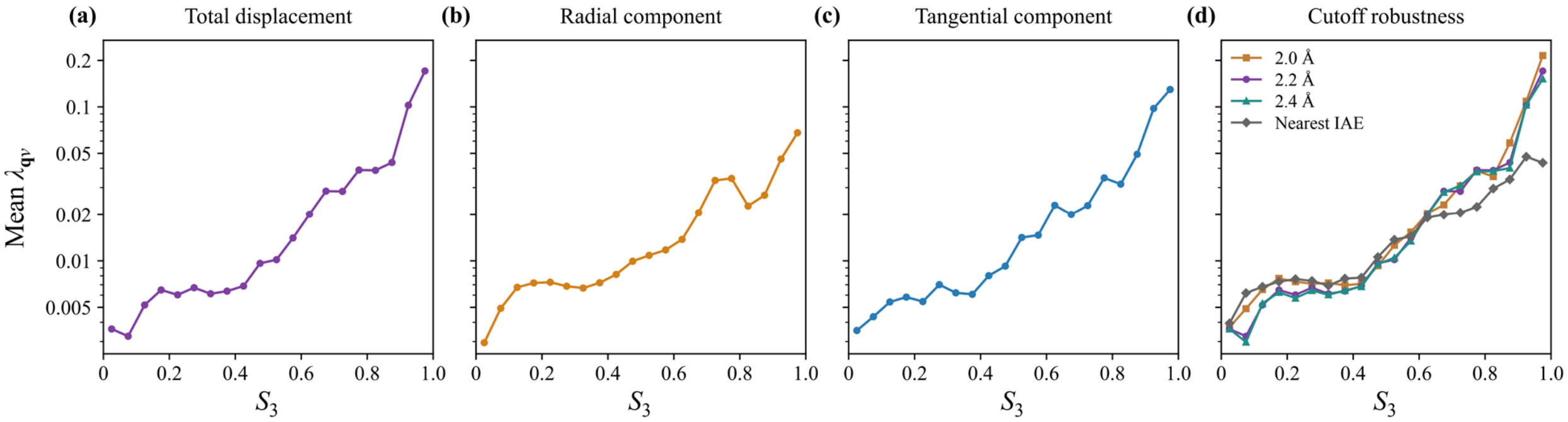

FIG. S9. IAE3 selectivity and $\lambda_{q,v}$ in $Li_6S$ at 50 GPa. Mean $\lambda_{q,v}$ and $S_3$ calculated from (a) total, (b) radial and (c) tangential Li displacements within 2.2 Å of the IAE centers. Radial and tangential components are defined parallel and perpendicular to the equilibrium Li-IAE direction respectively. (d) Comparison of total-displacement selectivity using cutoff distances of 2.0, 2.2, and 2.4 Å and an exclusive nearest-IAE assignment. Each point represents the arithmetic mean of $\lambda_{q,v}$ within a $S_3$ bin of width 0.05.

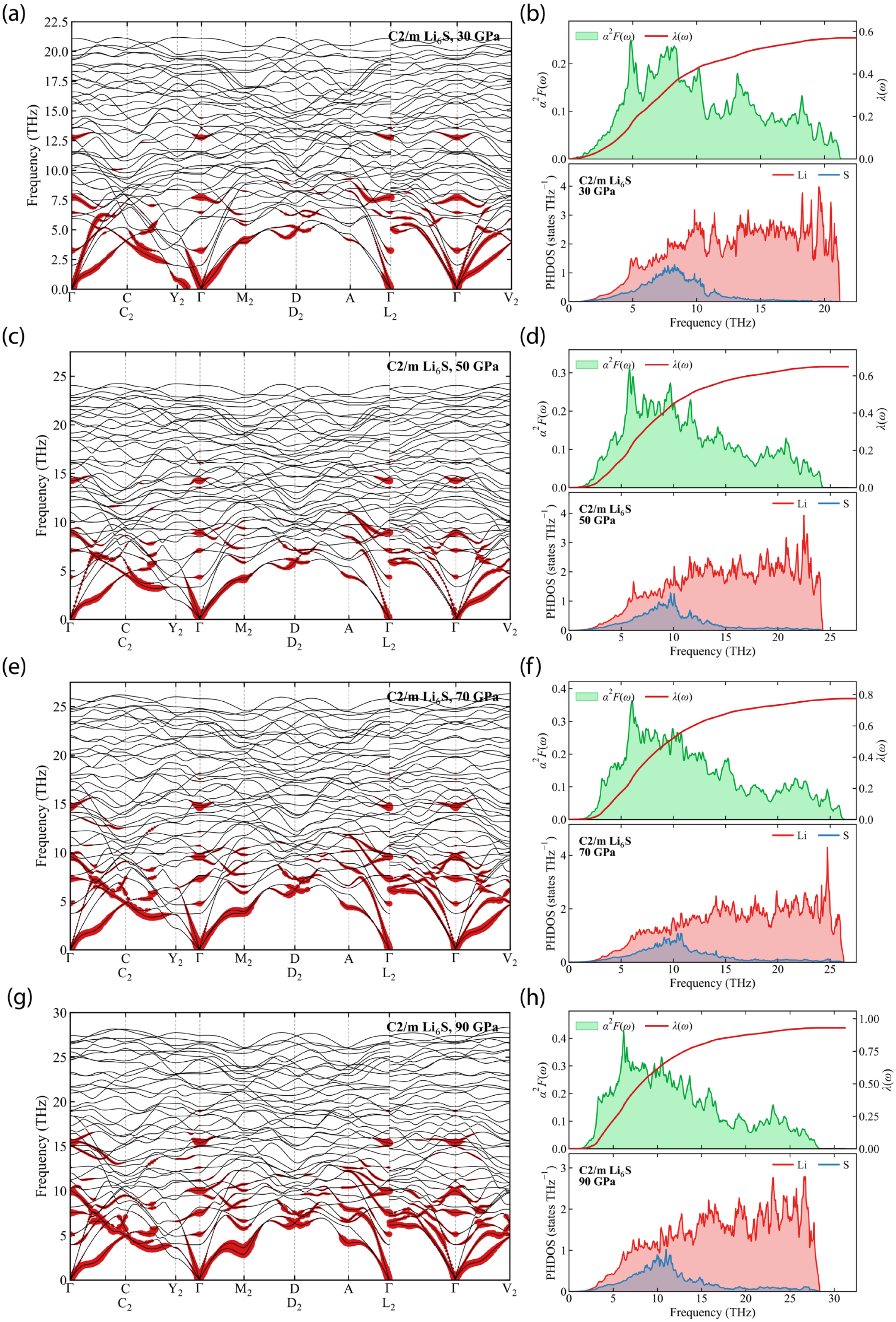

(a)
C2/m $Li_6S$, 30 GPa
Frequency (THz)
0.0 2.5 5.0 7.5 10.0 12.5 15.0 17.5 20.0 22.5
Γ C $C_2$ $Y_2$ Γ $M_2$ D $D_2$ A Γ $L_2$ Γ $V_2$
(b)
$\alpha^2F(\omega)$ $\lambda(\omega)$
$\alpha^2F(\omega)$
0.0 0.1 0.2
$\lambda(\omega)$
0.0 0.2 0.4 0.6
C2/m $Li_6S$
30 GPa
Li S
PHDOS (states $THz^{-1}$)
0 1 2 3 4
0 5 10 15 20
Frequency (THz)
(c)
C2/m $Li_6S$, 50 GPa
Frequency (THz)
0 5 10 15 20 25
Γ C $C_2$ $Y_2$ Γ $M_2$ D $D_2$ A Γ $L_2$ Γ $V_2$
(d)
$\alpha^2F(\omega)$ $\lambda(\omega)$
$\alpha^2F(\omega)$
0.0 0.1 0.2 0.3
$\lambda(\omega)$
0.0 0.2 0.4 0.6
C2/m $Li_6S$
50 GPa
Li S
PHDOS (states $THz^{-1}$)
0 1 2 3 4
0 5 10 15 20 25
Frequency (THz)
(e)
C2/m $Li_6S$, 70 GPa
Frequency (THz)
0 5 10 15 20 25
Γ C $C_2$ $Y_2$ Γ $M_2$ D $D_2$ A Γ $L_2$ Γ $V_2$
(f)
$\alpha^2F(\omega)$ $\lambda(\omega)$
$\alpha^2F(\omega)$
0.0 0.1 0.2 0.3 0.4
$\lambda(\omega)$
0.0 0.2 0.4 0.6 0.8
C2/m $Li_6S$
70 GPa
Li S
PHDOS (states $THz^{-1}$)
0 2 4
0 5 10 15 20 25
Frequency (THz)
(g)
C2/m $Li_6S$, 90 GPa
Frequency (THz)
0 5 10 15 20 25 30
Γ C $C_2$ $Y_2$ Γ $M_2$ D $D_2$ A Γ $L_2$ Γ $V_2$
(h)
$\alpha^2F(\omega)$ $\lambda(\omega)$
$\alpha^2F(\omega)$
0.0 0.1 0.2 0.3 0.4
$\lambda(\omega)$
0.00 0.25 0.50 0.75 1.00
C2/m $Li_6S$
90 GPa
Li S
PHDOS (states $THz^{-1}$)
0 1 2 3
0 5 10 15 20 25 30
Frequency (THz)

FIG. S10. Superconductivity of C2/m $Li_6S$. Phonon dispersion curve highlighted by mode-resolved EPC parameter $\lambda_{q,v}$ at (a) 30 GPa, (c) 50 GPa, (e) 70 GPa, and (g) 90 GPa. Frequency-resolved $\alpha^2F(\omega)$, cumulative $\lambda(\omega)$, and element-resolved PHDOS at (b) 30 GPa, (d) 50 GPa, (f) 70 GPa, and (i) 90GPa.

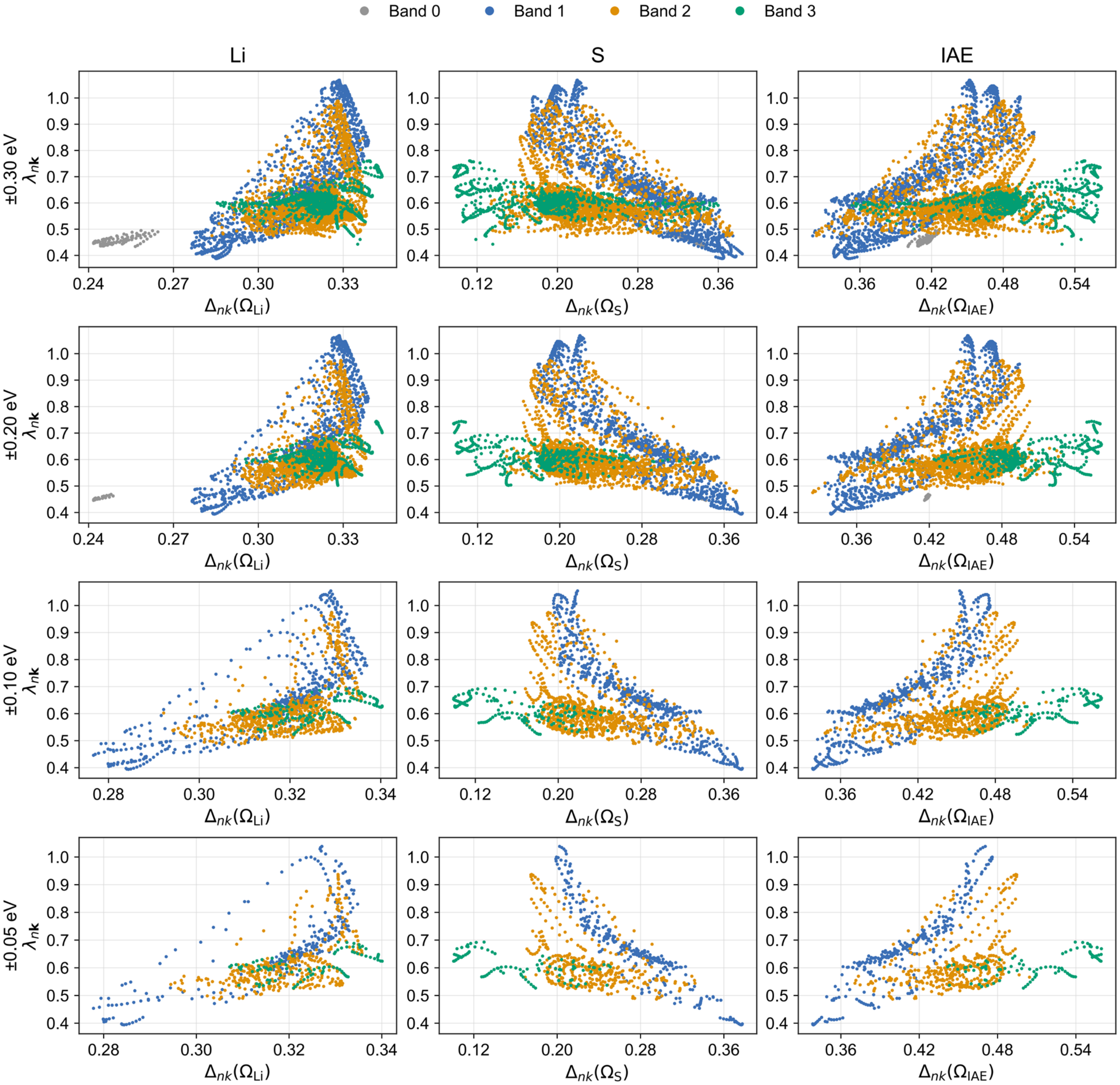

FIG. S11. Correlation between $\lambda_{n,k}$ and B-iLDOS, $\Delta_{nk}(\Omega_A)$, over Li, S and IAE basins in C2/m $Li_6S$ at 50 GPa with different energy window around Fermi level. Band 0 lies below band 1 in energy, with some of its sampled states being approximately 0.12 to 0.3 eV below $E_f$. It therefore only appears in the ±0.2 and ±0.3 eV windows.

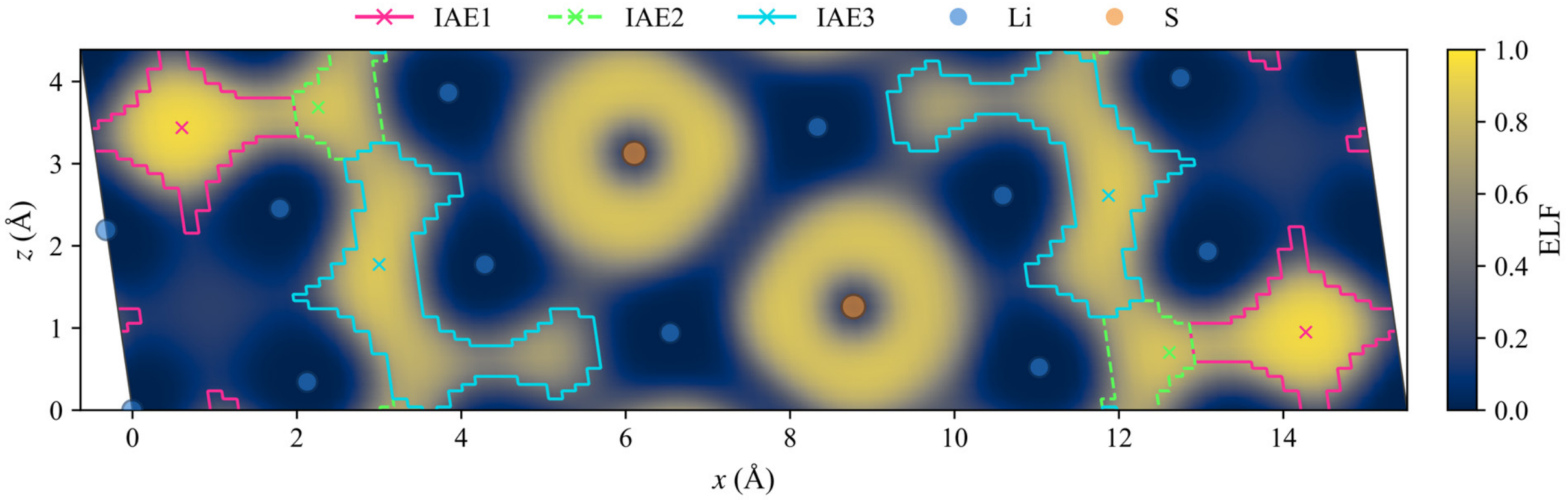

FIG. S12. IAE basin assignment based on Bader charge partition scheme on (010) plane of C2/m $Li_6S$ at 50 GPa. A single IAE1, IAE2 and IAE3 basin occupies 4.1%, 4.4% and 5.2% of the cell volume respectively. Considering the symmetry equivalent sites, the total IAE basin occupies 27.4% of the cell.

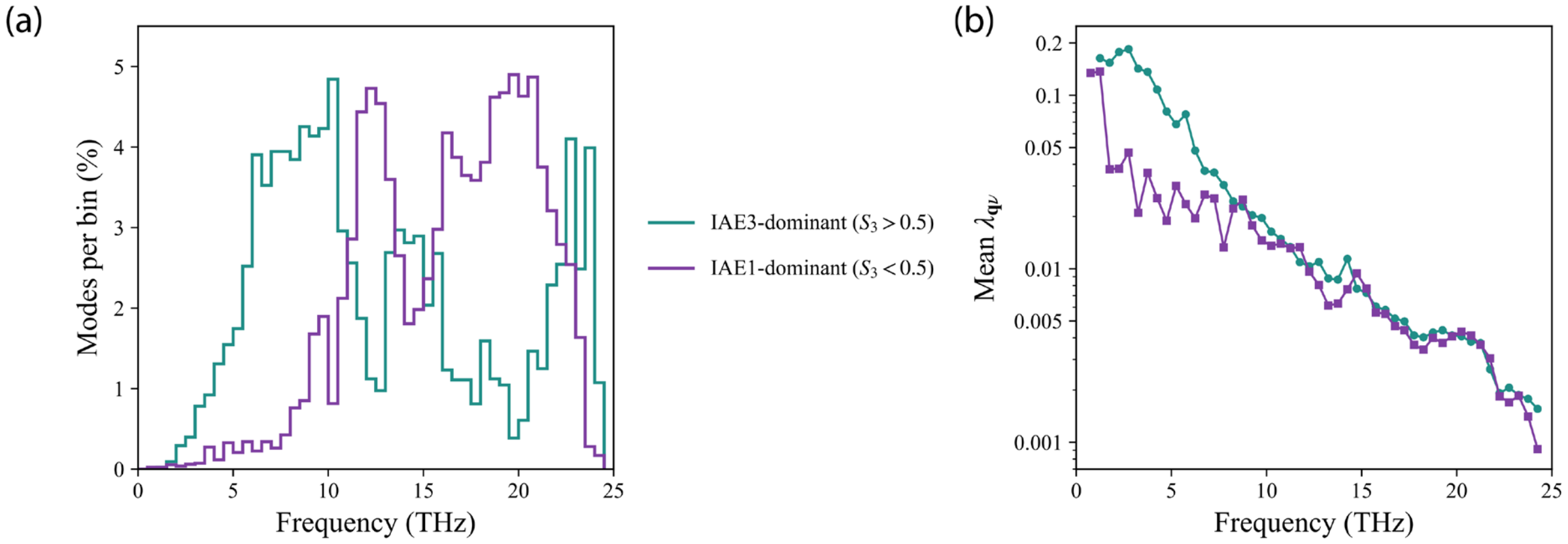

FIG. S13. Frequency-controlled analysis of $S_3$ in $Li_6S$ at 50 GPa. (a) distribution of phonon mode frequency clustered by IAE3-dominant and IAE1-dominant mode defined by the $S_3$ threshold value of 0.5. (b) Mean $\lambda_{qv}$ for IAE3-dominant and IAE1-dominant mode within a bin width of 0.5 THz.

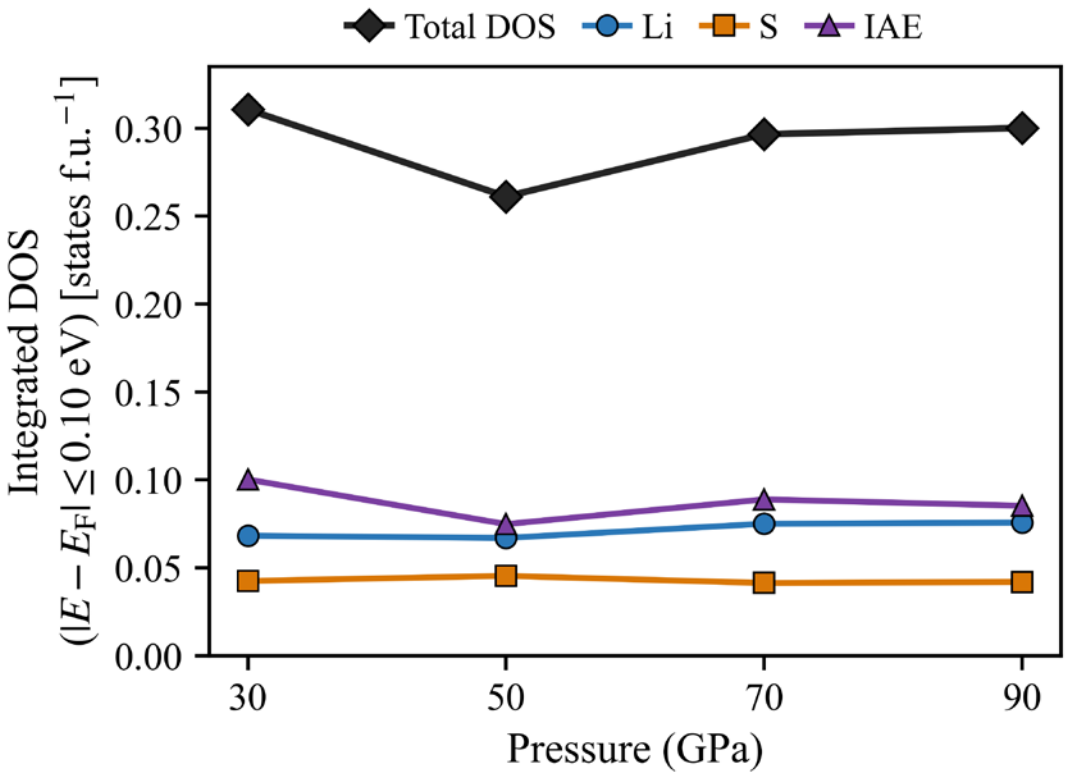

FIG. S14. The integrated DOS per f.u within 0.1 eV of Fermi level of C2/m $Li_6S$ at four pressures.

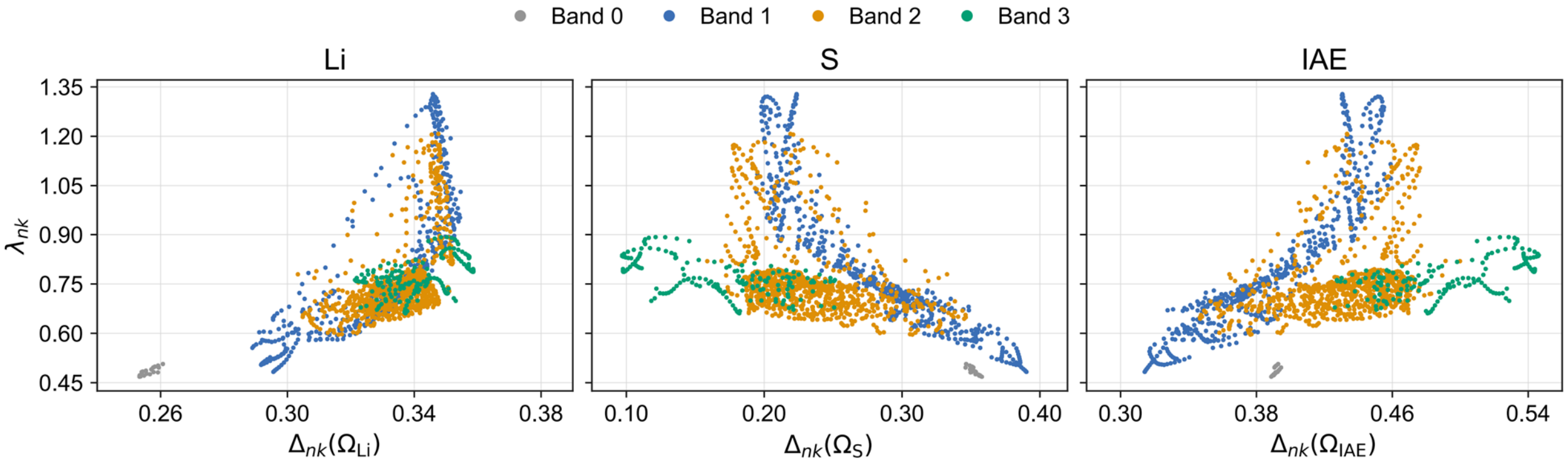

FIG. S15. Correlation between $\lambda_{n,k}$ and B-iLDOS, $\Delta_{nk}(\Omega_A)$, over Li, S and IAE basins in C2/m $Li_6S$ at 70 GPa using 0.1 eV energy window around $E_F$.

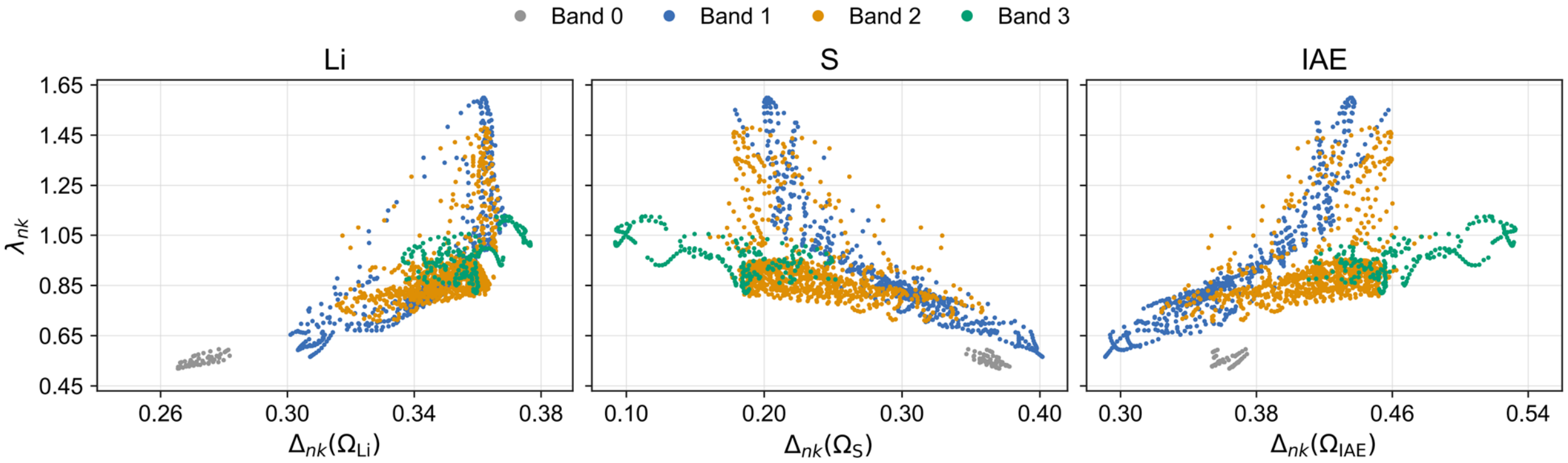

FIG. S16. Correlation between $\lambda_{n,k}$ and B-iLDOS, $\Delta_{nk}(\Omega_A)$, over Li, S and IAE basins in C2/m $Li_6S$ at 90 GPa using 0.1 eV energy window around $E_f$.

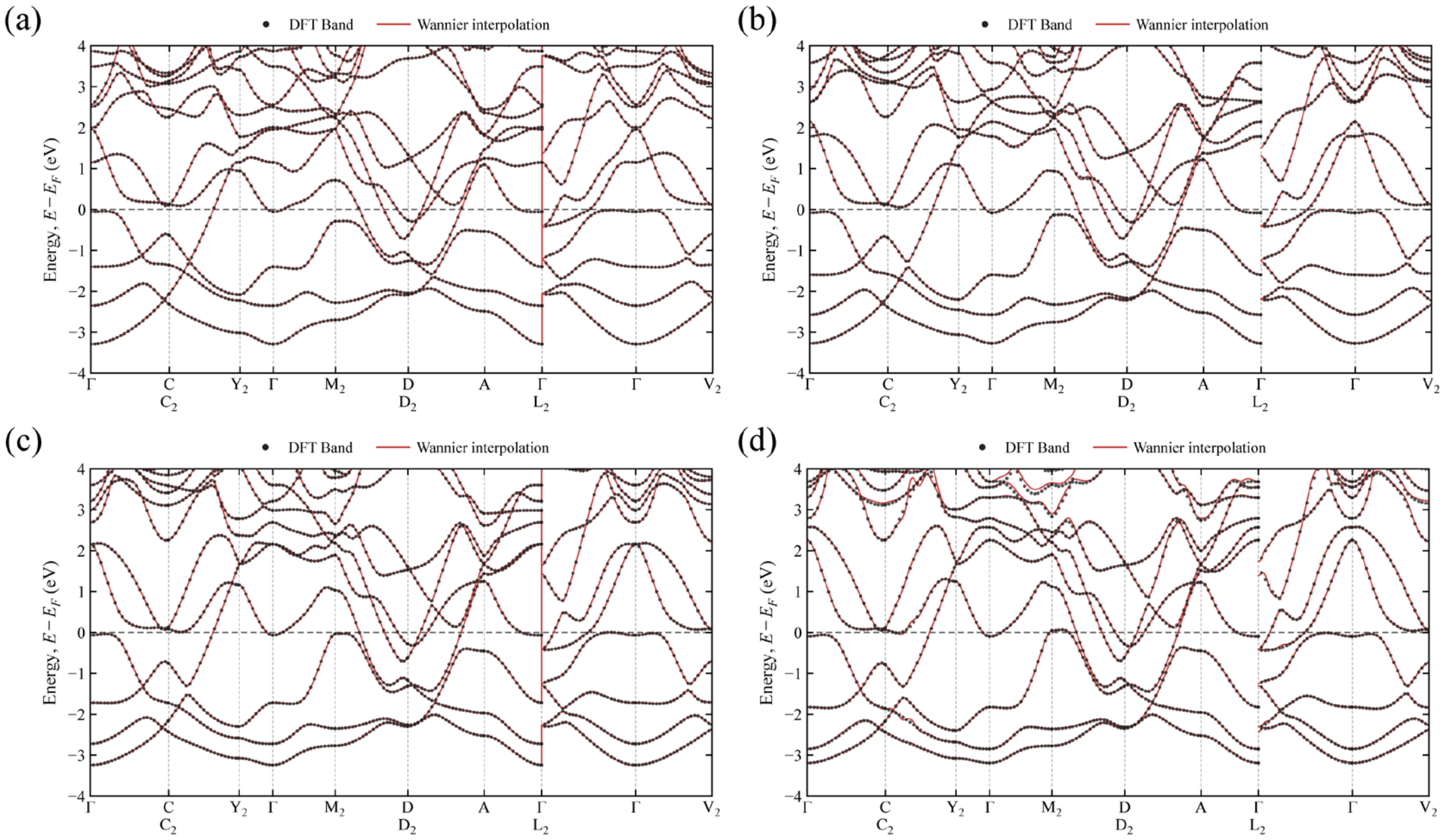

FIG. S17. Comparison between DFT-obtained band structure and Wannier interpolation of C2/m $Li_6S$ at (a) 30 GPa, (b) 50 GPa, (c) 70 GPa, and (d) 90 GPa.

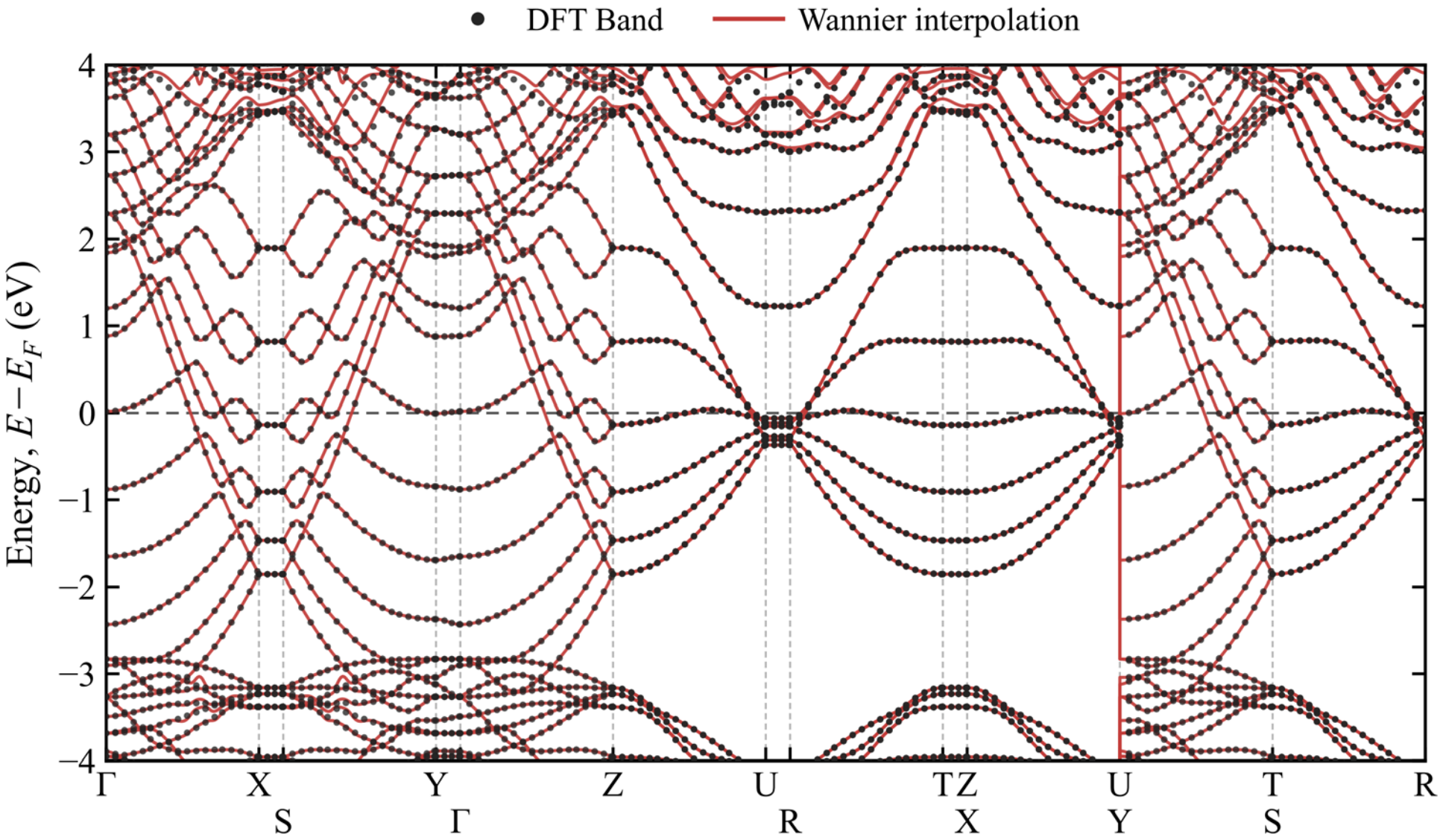

FIG. S18. Comparison between DFT-obtained band structure and Wannier interpolation of $Pmn2_1$ $Li_5S$ at ambient pressure.

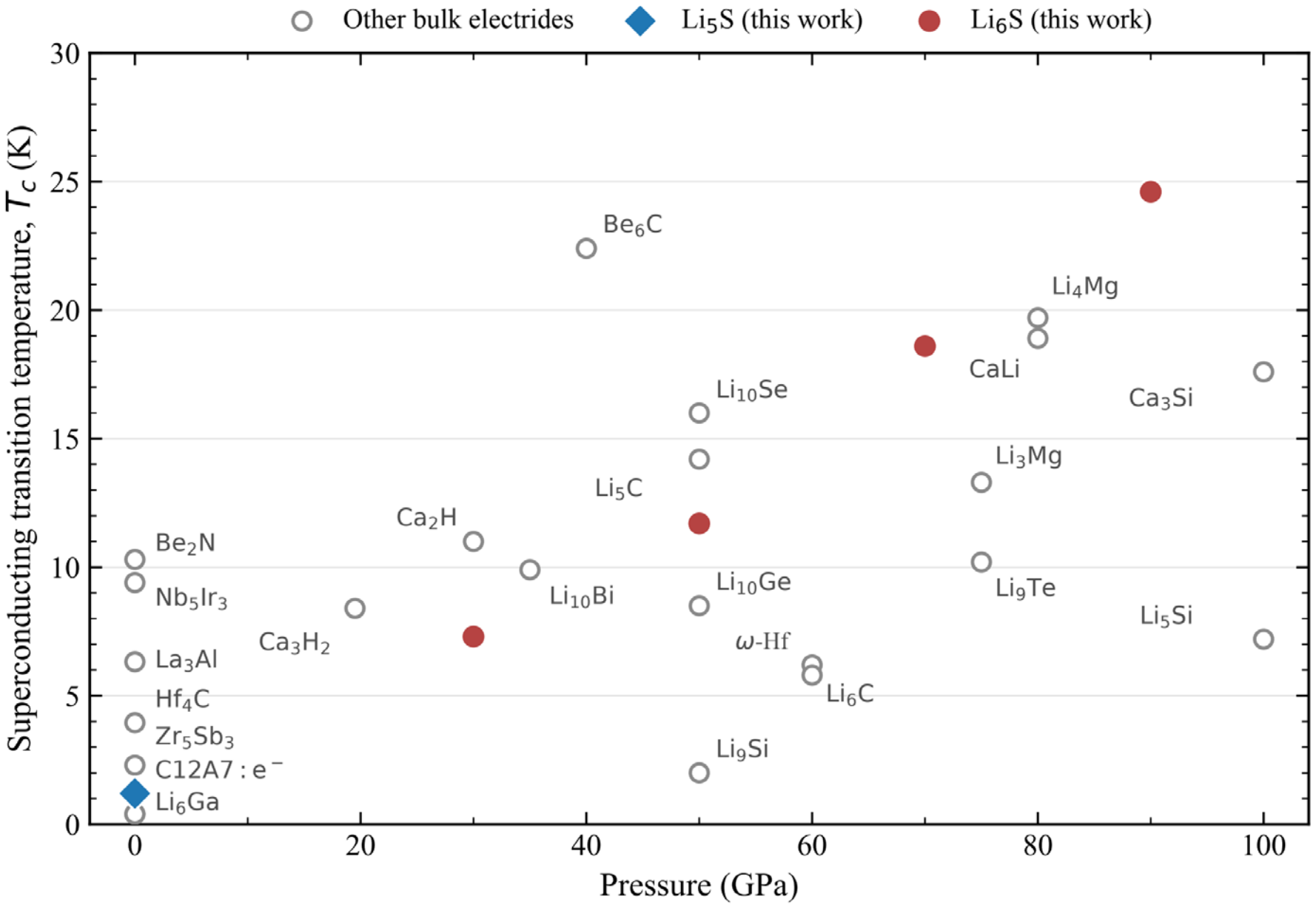

FIG. S19. Selected superconducting electride under 100 GPa [24–44].

# 3. Supplementary Tables

Table S1. The formation enthalpy (eV/atom) and energy above the hull (eV/atom) for all investigated composition at the four selected pressure. The lowest-enthalpy phase with lattice stability is selected at each composition and pressure.

| Composition | Ambient Pressure | | 20 GPa | | 50 GPa | | 100 GPa | |
| --- | --- | --- | --- | --- | --- | --- | --- | --- |
| | $\Delta H_f$ | $E_{\text{hull}}$ | $\Delta H_f$ | $E_{\text{hull}}$ | $\Delta H_f$ | $E_{\text{hull}}$ | $\Delta H_f$ | $E_{\text{hull}}$ |
| $Li_2S$ | -1.347 | 0 | -1.739 | 0 | -1.976 | 0 | -2.091 | 0 |
| $Li_3S$ | -0.946 | 0.064 | -1.328 | 0 | -1.642 | 0 | -1.817 | 0 |
| $Li_4S$ | -0.753 | 0.055 | -1.068 | 0 | -1.329 | 0 | -1.462 | 0.002 |
| $Li_5S$ | -0.645 | 0.028 | -0.886 | 0.004 | -1.108 | 0.005 | -1.217 | 0.011 |
| $Li_6S$ | -0.503 | 0.074 | -0.742 | 0.021 | -0.953 | 0.006 | -1.048 | 0.012 |
| $Li_7S$ | -0.433 | 0.072 | -0.664 | 0.004 | -0.843 | 0 | -0.934 | 0 |

Table S2. The IAE participation rate of selective phonon mode as defined in section 1.3. A scaling factor of 100 is applied to all $PR_X(qv)$ for improved readability. The last mode is an exception.

| q | v | $\lambda_{q,v}$ | Frequency (THz) | Li weight | $PR_{IAE1}(qv)$ | $PR_{IAE2}(qv)$ | $PR_{IAE3}(qv)$ |
| --- | --- | --- | --- | --- | --- | --- | --- |
| (0.4, 0.4, 0) | 1 | 0.532 | 3.20 | 98.6% | 0.38 | 16.86 | 17.53 |
| (0.4, 0.3, 0) | 1 | 0.427 | 3.36 | 97.6% | 0.98 | 15.94 | 16.66 |
| (0.4, 0.8, 0.125) | 1 | 0.376 | 2.86 | 93.0% | 3.80 | 11.94 | 12.61 |
| (0.1, 0.7, 0.125) | 1 | 0.375 | 3.02 | 92.7% | 4.75 | 11.91 | 12.69 |
| (0.1, 0.6, 0.125) | 1 | 0.350 | 3.66 | 93.4% | 3.80 | 12.03 | 12.58 |
| (0.5, 0.5, 0) | 3 | 0.042 | 3.57 | 79.7% | 10.81 | 2.26 | 2.21 |
| (0.4, 0.6, 0.25) | 3 | 0.007 | 5.09 | 76.1% | 9.21 | 3.45 | 3.06 |
| (0.4, 0.6, 0.125) | 2 | 0.017 | 3.94 | 80.3% | 9.31 | 4.00 | 3.84 |
| (0, 0, 0) | 26 | 0.0002 | 16.3 | 99.6% | 14.17 | 2.43 | 2.38 |
| (0.4, 0.4, 0.5) | 3 | 0.004 | 7.04 | 84.6% | 2.93 | 12.6 | 10.29 |

Table S3. Summary of correlation between state-resolved EPC parameter $\lambda_{n,k}$ and B-iLDOS of Li, S and IAEs basins in C2/m $Li_6S$ for 50-90 GPa. The 30 GPa results are excluded since the basin decomposition was not reproducible under the same partition scheme. Band 0 is excluded for 70 GPa and 90 GPa for fair comparison.

| Pressure | Scope | Number of states | Mean $\lambda_{n,k}$ | Pearson r: Li | Pearson r: S | Pearson r: IAE |
|---|---|---|---|---|---|---|
| 50 | Bands 1 - 3 | 6,129 | 0.640 | +0.606 | -0.426 | +0.346 |
| | Band 1 | 2,243 | 0.674 | +0.771 | -0.916 | +0.884 |
| | Band 2 | 3,222 | 0.622 | +0.526 | -0.433 | +0.387 |
| | Band 3 | 664 | 0.609 | +0.497 | -0.532 | +0.539 |
| 70 | Bands 1 - 3 | 6,123 | 0.779 | +0.618 | -0.484 | +0.396 |
| | Band 1 | 1,983 | 0.814 | +0.754 | -0.899 | +0.904 |
| | Band 2 | 3,468 | 0.766 | +0.542 | -0.393 | +0.325 |
| | Band 3 | 672 | 0.769 | +0.498 | -0.549 | +0.562 |
| 90 | Bands 1 - 3 | 6,447 | 0.923 | +0.652 | -0.598 | +0.522 |
| | Band 1 | 2,137 | 0.941 | +0.752 | -0.898 | +0.915 |
| | Band 2 | 3,532 | 0.923 | +0.497 | -0.432 | +0.395 |
| | Band 3 | 778 | 0.964 | +0.455 | -0.617 | +0.659 |

Table S4. Superconductivity convergence tests for C2/m $Li_6S$ at 50 GPa under different mesh densities.

| Coarse *q*-mesh | Coarse k-mesh | Fine *q*-mesh | Fine *k*-mesh | $\omega_{log}$(THz) | $\lambda$ | Tc (K) |
|---|---|---|---|---|---|---|
| 4 x 4 x 4 | 12 x 12 x 12 | 24 x 24 x 24 | 24 x 24 x 24 | 7.42 | 0.682 | 12.07 |
| 5 x 5 x 4 | 10 x 10 x 8 | 30 x 30 x 24 | 30 x 30 x 24 | 7.50 | 0.653 | 10.89 |
| 5 x 5 x 4 | 15 x 15 x 12 | 30 x 30 x 24 | 30 x 30 x 24 | 7.45 | 0.649 | 10.61 |
| 5 x 5 x 4 | 15 x 15 x 12 | 36 x 36 x 30 | 36 x 36 x 30 | 7.45 | 0.649 | 10.61 |
| 6 x 6 x 5 | 12 x 12 x 10 | 24 x 24 x 20 | 24 x 24 x 20 | 7.33 | 0.649 | 10.47 |

Table S5. Structural information of predicted Li-S phases.

| Phases | Pressure (GPa) | Lattice Parameters (Å, °) | Atoms | Wyckoff Positions (fractional) | | |
|---|---|---|---|---|---|---|
| | | | | $x$ | $y$ | $z$ |
| $Pmn2_1$ $Li_5S$ | 1 atm | $a = 4.090033$<br>$b = 4.093398$<br>$c = 25.290318$<br>α = 90.000000<br>β = 90.000000<br>γ = 90.000000 | Li (2a) | 0.000000 | 0.762986 | 0.112290 |
| | | | Li (2a) | 0.500000 | 0.262883 | 0.775197 |
| | | | Li (2a) | 0.000000 | 0.302687 | 0.500623 |
| | | | Li (2a) | 0.500000 | 0.291116 | 0.411572 |
| | | | Li (2a) | 0.500000 | 0.262686 | 0.224779 |
| | | | Li (2a) | 0.500000 | 0.755035 | 0.319428 |
| | | | Li (2a) | 0.500000 | 0.262939 | 0.112300 |
| | | | Li (2a) | 0.500000 | 0.262990 | 0.999992 |
| | | | Li (2a) | 0.500000 | 0.755912 | 0.677136 |
| | | | Li (2a) | 0.000000 | 0.790581 | 0.411514 |
| | | | S (2a) | 0.500000 | 0.762991 | 0.943844 |
| | | | S (2a) | 0.500000 | 0.762948 | 0.168706 |
| $P6_3/m$ $Li_3S$ | 20 | $a = 5.064388$<br>$b = 5.064388$<br>$c = 3.719313$<br>α = 90.000000<br>β = 90.000000<br>γ = 120.000000 | Li (6h) | 0.343829 | 0.171915 | 0.250000 |
| | | | S (2c) | 0.333333 | 0.666667 | 0.250000 |
| $Cmmm$ $Li_4S$ | 20 | $a = 3.429379$<br>$b = 17.496121$<br>$c = 3.423744$<br>α = 90.000000<br>β = 90.000000<br>γ = 90.000000 | Li (4i) | 0.000000 | 0.192658 | 0.000000 |
| | | | Li (4j) | 0.500000 | 0.191539 | 0.500000 |
| | | | Li (4i) | 0.000000 | 0.404626 | 0.000000 |
| | | | Li (2a) | 0.000000 | 0.000000 | 0.000000 |
| | | | Li (2c) | 0.500000 | 0.000000 | 0.500000 |
| | | | S (4j) | 0.000000 | 0.099584 | 0.500000 |
| $Pbcm$ $Li_5S$ | 20 | $a = 3.776983$<br>$b = 7.731738$<br>$c = 8.693512$<br>α = 90.000000<br>β = 90.000000<br>γ = 90.000000 | Li (4d) | 0.250000 | 0.309572 | 0.839806 |
| | | | Li (4d) | 0.750000 | 0.161031 | 0.423732 |
| | | | Li (4d) | 0.750000 | 0.332529 | 0.156606 |
| | | | Li (4d) | 0.750000 | 0.998205 | 0.665226 |
| | | | Li (4d) | 0.250000 | 0.530501 | 0.097937 |
| | | | S (4d) | 0.250000 | 0.161303 | 0.583164 |
| *Ccce* $Li_6S$ | 20 | $a = 5.251233$<br>$b = 10.919827$<br>$c = 5.308342$<br>$\alpha = 90.000000$<br>$\beta = 90.000000$<br>$\gamma = 90.000000$ | Li (8f)<br>Li (16i)<br>S (4a) | 0.500000<br>0.671725<br>0.500000 | 0.783161<br>0.600450<br>0.000000 | 0.500000<br>0.673838<br>0.500000 |
| *Cmcm* $Li_7S$ | 20 | $a = 8.594591$<br>$b = 10.375954$<br>$c = 3.837713$<br>$\alpha = 90.000000$<br>$\beta = 90.000000$<br>$\gamma = 90.000000$ | Li (8g)<br>Li (8g)<br>Li (8g)<br>Li (4c)<br>S (4c) | 0.910922<br>0.908085<br>0.155190<br>0.326389<br>0.165706 | 0.386797<br>0.123550<br>0.272613<br>0.500000<br>0.500000 | 0.250000<br>0.250000<br>0.250000<br>0.750000<br>0.250000 |
| *Cmmm* $Li_4S$ | 50 | $a = 3.208674$<br>$b = 16.044782$<br>$c = 3.202823$<br>$\alpha = 90.000000$<br>$\beta = 90.000000$<br>$\gamma = 90.000000$ | Li (4i)<br>Li (4j)<br>Li (4i)<br>Li (2a)<br>Li (2c)<br>S (4j) | 0.000000<br>0.500000<br>0.000000<br>0.000000<br>0.500000<br>0.000000 | 0.193789<br>0.195190<br>0.402829<br>0.000000<br>0.000000<br>0.100742 | 0.000000<br>0.500000<br>0.000000<br>0.000000<br>0.500000<br>0.500000 |
| *Cmmm* $Li_5S$ | 50 | $a = 3.261124$<br>$b = 9.505747$<br>$c = 3.202420$<br>$\alpha = 90.000000$<br>$\beta = 90.000000$<br>$\gamma = 90.000000$ | Li (4j)<br>Li (4i)<br>Li (2b)<br>S (2d) | 0.500000<br>0.000000<br>0.500000<br>0.000000 | 0.159277<br>0.157888<br>0.000000<br>0.000000 | 0.500000<br>0.000000<br>0.000000<br>0.500000 |
| *C2/m* $Li_6S$ | 50 | $a = 15.506917$<br>$b = 3.351380$<br>$c = 4.432812$<br>$\alpha = 90.000000$<br>$\beta = 98.203866$<br>$\gamma = 90.000000$ | Li (4i)<br>Li (4i)<br>Li (2c)<br>Li (4i)<br>Li (4i)<br>Li (4i)<br>Li (2a)<br>S (4i) | 0.292881<br>0.216210<br>0.000000<br>0.361527<br>0.069407<br>0.359792<br>0.000000<br>0.077304 | 0.000000<br>0.500000<br>0.000000<br>0.500000<br>0.500000<br>0.500000<br>0.000000<br>0.500000 | 0.404343<br>0.119170<br>0.500000<br>0.440667<br>0.785499<br>0.921555<br>0.000000<br>0.287385 |
| P-1 $Li_7S$ | 50 | a = 4.468808<br>b = 7.734866<br>c = 8.150366<br>α = 69.649538<br>β = 98.386990<br>γ = 99.020693 | Li (2i) | 0.707169 | 0.398013 | 0.955189 |
| | | | Li (2i) | 0.781979 | 0.622182 | 0.060296 |
| | | | Li (2i) | 0.731544 | 0.878954 | 0.605640 |
| | | | Li (2i) | 0.742765 | 0.123841 | 0.398481 |
| | | | Li (2i) | 0.180514 | 0.615304 | 0.559022 |
| | | | Li (2i) | 0.331513 | 0.353897 | 0.463631 |
| | | | Li (2i) | 0.104423 | 0.645858 | 0.311582 |
| | | | Li (2i) | 0.442092 | 0.387568 | 0.703880 |
| | | | Li (2i) | 0.935552 | 0.887851 | 0.358103 |
| | | | Li (2i) | 0.862239 | 0.130502 | 0.901544 |
| | | | Li (2i) | 0.025279 | 0.370577 | 0.210527 |
| | | | Li (2i) | 0.792956 | 0.876290 | 0.859847 |
| | | | Li (2i) | 0.632945 | 0.877256 | 0.127364 |
| | | | Li (2i) | 0.683694 | 0.139231 | 0.135858 |
| | | | S (2i) | 0.571704 | 0.120983 | 0.648747 |
| | | | S (2i) | 0.483428 | 0.641575 | 0.793503 |
| *Pm-3m* $Li_3S$ | 100 | *a = 3.008187*<br>*b = 3.008187*<br>*c = 3.008187*<br>α = 90.000000<br>β = 90.000000<br>γ = 90.000000 | Li (3c) | 0.500000 | 0.000000 | 0.500000 |
| | | | S (1a) | 0.000000 | 0.000000 | 0.000000 |
| *Imma* $Li_4S$ | 100 | *a = 3.160101*<br>*b = 4.193485*<br>*c = 9.966375*<br>α = 90.000000<br>β = 90.000000<br>γ = 90.000000 | Li (8h) | 0.500000 | 0.509706 | 0.199187 |
| | | | Li (4e) | 0.500000 | 0.250000 | 0.391050 |
| | | | Li (4b) | 0.500000 | 0.500000 | 0.000000 |
| | | | S (4e) | 0.500000 | 0.750000 | 0.394223 |
| *Cmmm* $Li_5S$ | 100 | *a = 3.220775*<br>*b = 7.349282*<br>*c = 3.286921*<br>α = 90.000000<br>β = 90.000000<br>γ = 90.000000 | Li (4j) | 0.000000 | 0.344641 | 0.500000 |
| | | | Li (4i) | 0.000000 | 0.177982 | 0.000000 |
| | | | Li (2d) | 0.000000 | 0.000000 | 0.500000 |
| | | | S (2b) | 0.500000 | 0.000000 | 0.000000 |
| P-1 $Li_6S$ | 100 | $a = 3.229404$<br>$b = 5.182634$<br>$c = 8.484704$<br>α = 102.967276<br>β = 100.863120<br>γ = 90.255832 | Li (2i) | 0.948900 | 0.829744 | 0.395379 |
| | | | Li (2i) | 0.380332 | 0.867708 | 0.261190 |
| | | | Li (2i) | 0.096494 | 0.838492 | 0.689990 |
| | | | Li (2i) | 0.422365 | 0.450783 | 0.345959 |
| | | | Li (2i) | 0.710239 | 0.482866 | 0.920384 |
| | | | Li (2i) | 0.491464 | 0.199872 | 0.485365 |
| | | | Li (2i) | 0.867815 | 0.527234 | 0.237283 |
| | | | Li (2i) | 0.233142 | 0.824801 | 0.965121 |
| | | | Li (2i) | 0.320544 | 0.148279 | 0.143033 |
| | | | S (2i) | 0.192908 | 0.175345 | 0.885571 |
| | | | S (1g) | 0.000000 | 0.500000 | 0.500000 |
| P-1 $Li_7S$ | 100 | a = 4.124870<br>b = 7.139252<br>c = 7.591851<br>α = 70.207673<br>β = 81.278774<br>γ = 80.415499 | Li (2i) | 0.713688 | 0.605533 | 0.039873 |
| | | | Li (2i) | 0.774853 | 0.371632 | 0.946904 |
| | | | Li (2i) | 0.735192 | 0.119665 | 0.396184 |
| | | | Li (2i) | 0.742972 | 0.876370 | 0.601609 |
| | | | Li (2i) | 0.180067 | 0.382066 | 0.450169 |
| | | | Li (2i) | 0.331834 | 0.645383 | 0.537380 |
| | | | Li (2i) | 0.086610 | 0.358779 | 0.696340 |
| | | | Li (2i) | 0.449575 | 0.615490 | 0.296860 |
| | | | Li (2i) | 0.931659 | 0.114869 | 0.642750 |
| | | | Li (2i) | 0.860219 | 0.871795 | 0.096348 |
| | | | Li (2i) | 0.025263 | 0.624917 | 0.787241 |
| | | | Li (2i) | 0.801397 | 0.123956 | 0.142835 |
| | | | Li (2i) | 0.634608 | 0.122872 | 0.875695 |
| | | | Li (2i) | 0.678181 | 0.863787 | 0.862215 |
| | | | S (2i) | 0.576009 | 0.876377 | 0.347933 |
| | | | S (2i) | 0.481864 | 0.363712 | 0.208236 |